# Physics-informed neural modeling of confocal point spread functions for image formation and deconvolution

F. Z. Goffi,[1,2,*] M. Soltaninezhad,[1,2] E. Corbetta,[1,2] F. P. Larios,[3,4] P. M. Jordan,[5,6] O. Werz,[5,6] C. Eggeling,[3,4,6] and T. Bocklitz[1,2]

[1] *Department Photonic Data Science, Leibniz Institute of Photonic Technology, Jena, Germany*
[2] *Workgroup Photonic Data Science, Institute of Physical Chemistry and Abbe Center of Photonics, Friedrich Schiller University Jena, Germany*
[3] *Institute of Applied Optics and Biophysics, Friedrich Schiller University Jena, Germany*
[4] *Department of Biophysical Imaging, Leibniz Institute of Photonic Technology, Jena, Germany*
[5] *Department of Pharmaceutical/Medicinal Chemistry, Institute of Pharmacy, Friedrich Schiller University Jena, Germany*
[6] *Jena Center for Soft Matter (JCSM), Friedrich Schiller University Jena, Germany*
[*] *fatima.goffi@leibniz-ipht.de*

**Abstract:** We present a physics-informed neural network (PINN) for effective object-space confocal microscope point spread function (PSF) modeling from the axisymmetric paraxial Helmholtz equation. The network predicts the complex excitation field envelope without measured PSF supervision, and the confocal PSF is constructed using matched illumination–detection and small pinhole approximations. For measured and simulated data based on fluorescent nanobeads of 23 nm in diameter, the PINN-derived lateral FWHM lies between the Huygens-simulated value and the value of the PSF measured from the microscope. The derived PSF is further evaluated through parameter-dependent resolution trends, synthetic image formation, and Richardson–Lucy deconvolution of experimental confocal images, demonstrating low-cost post-training evaluation and consistent agreement with measured-PSF-based references.

## 1. Introduction

Confocal fluorescence microscopy combines focused excitation with spatially selective detection to suppress out-of-focus fluorescence and provide optical sectioning of biological specimens [1–3]. Its imaging performance is characterized by the point spread function (PSF), which describes the response of the microscope to an ideal point emitter. The PSF determines the lateral and axial resolution, influences the apparent size and contrast of imaged structures, and governs the transfer of fluorescence intensity from the specimen to the recorded image [4, 5].

Reliable PSF characterization is therefore important for microscope quality assessment, image simulation, and computational restoration. PSFs measured from the microscope capture its effective response under the conditions of acquisition, whereas computational PSFs are generated from specified optical parameters and modeling assumptions. Wave-optical methods and specialized simulation software provide established approaches for PSF calculation [2, 3, 6]. Their agreement with experimental measurements, however, depends on the extent to which the adopted model represents the relevant illumination, detection, pinhole, aberration, and system-specific optical effects.

The PSF also directly affects downstream image-processing results. Under a linear and shift invariant approximation, fluorescence image formation is described by convolution of the fluorophore distribution with the microscope PSF [7]. Conversely, deconvolution estimates the underlying distribution from a measured image using an assumed PSF. Richardson–Lucy deconvolution is a widely used iterative approach for this inverse problem [8, 9]. Because the resulting reconstruction depends on the supplied kernel, a PSF model should be evaluated not only through profile-based quantities such as the full width at half maximum, but also through its influence on forward image formation and deconvolution.

Classical wave-optical PSF computation is well established, but repeated evaluation may become computationally demanding in parameter studies, optimization procedures, or PSF-dependent image-processing workflows. Physics-informed neural networks (PINNs) provide an alternative approach in which an unknown physical field is represented by a differentiable neural network constrained by the governing differential equation and associated initial and boundary conditions [10–13]. Spatial derivatives required by the governing equation are evaluated through automatic differentiation [14], reducing the need for paired input–output field solutions during training. Applications of physics-informed learning to computational optics have also been demonstrated for three-dimensional electromagnetic diffraction modeling of optical metasurfaces [15]. However, PINNs may present optimization challenges associated with imbalanced loss terms and insufficient sampling of difficult regions of the solution domain [16,17].

In the present work, the unknown quantity is the local complex excitation field envelope governed by an axisymmetric paraxial Helmholtz equation. Exploiting rotational symmetry reduces the spatial problem to the radial and axial coordinates $(\rho, z)$. The PINN predicts the real and imaginary components of the excitation field, from which the illumination PSF is obtained.

The resulting confocal PSF is formulated in object space and represents the detected response to a point fluorophore positioned relative to the nominal specimen focus [2,18–20]. The specimen focal plane and the detector-side pinhole plane are physically distinct but optically conjugate. The present formulation is a reduced model rather than an explicit simulation of the complete laser-to-detector optical train. The detection PSF is approximated by the illumination PSF under the matched illumination–detection assumption [18,20], while the backprojected pinhole is represented by an area-weighted Dirac distribution under the small pinhole approximation [21–23]. Consequently, the effective confocal PSF reduces to a scaled square of the illumination PSF and does not independently represent emission-wavelength detection effects, finite pinhole broadening, or detector-side aberrations.

The network is trained for one optical parameter set at a time and therefore acts as a physics-informed surrogate for the corresponding paraxial excitation field. It is not a neural-operator model trained to learn a solution map across a family of optical parameters or input functions [24,25]. Variations in numerical aperture or excitation wavelength are consequently evaluated using separately trained PINNs. The overall PINN-based workflow is summarized in Fig. 1.

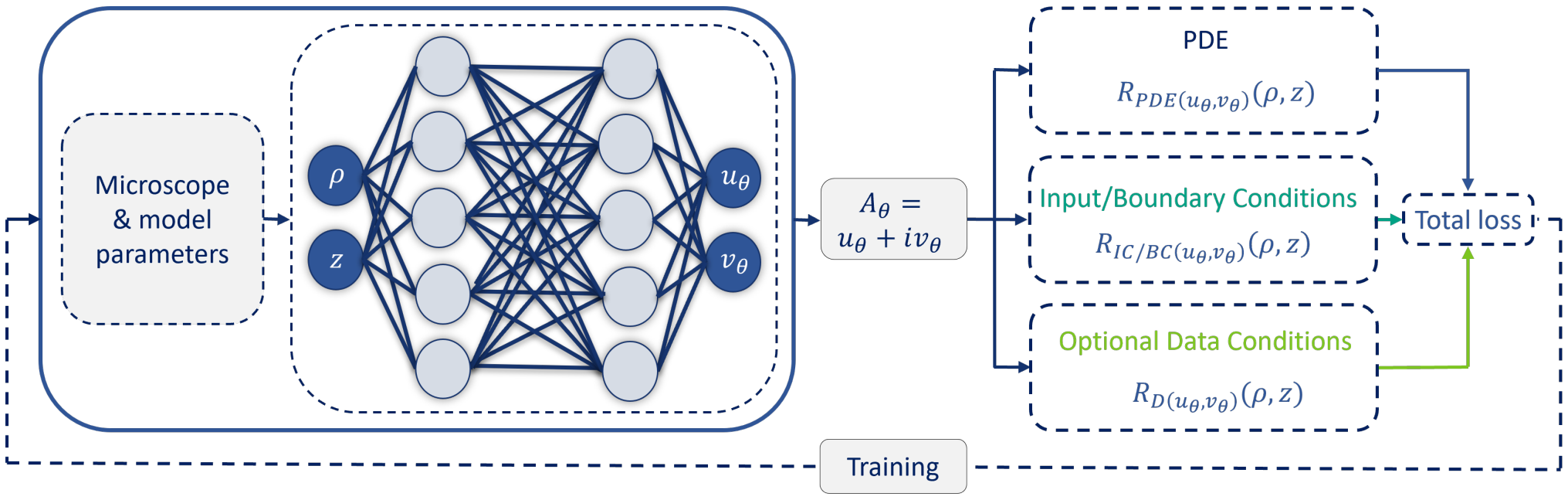

Fig. 1. Physics-informed neural network framework for effective object-space confocal PSF modeling. The network receives the spatial coordinates and predicts the complex excitation field envelope. Training enforces the paraxial equation and the prescribed input, boundary, and axis conditions. The optional data branch is inactive in this study; no measured or simulated field data and no measured PSF targets are used during training. The predicted field is converted after training into an effective confocal PSF using the adopted illumination–detection and small pinhole approximations.

The principal contribution of this work is a physics-informed route from a PDE-constrained complex excitation field to an effective object-space confocal PSF without measured PSF supervision. To validate our model, we measured as well as simulated confocal microscope data taken on fluorescent nanobeads. Specifically, we employed GATTA-Beads (Brightline, GATTAquant GmbH, Munich, Germany) and consequently denote such measurements and simulations as the GATTA-bead configuration. For the baseline red GATTA-bead configuration, the PINN-derived focal-plane response is compared with a Huygens-simulated PSF and a PSF measured from the microscope. The framework is then evaluated at three complementary levels: consistency of the lateral resolution trends under changes in microscope parameters, forward image formation using synthetic blob, filament, and network structures, and Richardson–Lucy deconvolution of experimental confocal images of TOM20-labeled mitochondria. These evaluations assess both the optical behavior of the derived PSF and its consequences in forward and inverse imaging tasks. The model is intended as a rapidly evaluable surrogate for a fixed optical configuration rather than as a replacement for a more comprehensive wave-optical microscope model.

The remainder of the paper introduces the paraxial forward model, imposed conditions, PINN architecture, and training procedure, followed by the microscope parameters and computational scales. The mapping from the learned excitation field to the effective confocal PSF is then described, followed by the red GATTA-bead comparison, parameter variation analysis, synthetic image formation, and experimental-image deconvolution. The paper concludes with a discussion of the findings, limitations, and potential extensions. Detailed PINN loss definitions, training settings, analytical PSF derivations, field and PSF visualizations, measured PSF acquisition and specimen information, and complementary deconvolution examples are provided in Supplement 1.

## 2. Paraxial wave-optical forward model

### 2.1. Paraxial Helmholtz equation

Let $\mathbf{r} = (x, y, z) = (\boldsymbol{\rho}, z)$ with $\rho = \sqrt{x^2 + y^2}$. In the source-free propagation region, the scalar monochromatic field $E(\mathbf{r})$ satisfies the Helmholtz equation

$$\left(\nabla^2 + 4\pi^2\kappa^2\right) E(\mathbf{r}) = 0, \tag{1}$$

where $\kappa = n/\lambda_{\mathrm{ex}}$ is the wavenumber in cycles per unit length, $n$ is the refractive index of the propagation medium, and $\lambda_{\mathrm{ex}}$ is the free-space excitation wavelength [26].

Under axial symmetry ($\partial_\phi = 0$), the cylindrical Laplacian becomes

$$\nabla^2 = \frac{\partial^2}{\partial\rho^2} + \frac{1}{\rho}\frac{\partial}{\partial\rho} + \frac{\partial^2}{\partial z^2}. \tag{2}$$

We write the field as a slowly varying envelope times a rapidly oscillating carrier,

$$E(\rho, z) = A(\rho, z)\, e^{i2\pi\kappa z}. \tag{3}$$

Neglecting the second axial derivative of the envelope gives the paraxial Helmholtz equation

$$\left(\frac{\partial^2}{\partial\rho^2} + \frac{1}{\rho}\frac{\partial}{\partial\rho} + i4\pi\kappa\frac{\partial}{\partial z}\right) A(\rho, z) = 0. \tag{4}$$

This equation is the scalar, forward-propagating paraxial model adopted in the present work [2]. It is used here as a reduced governing model for constructing a physics-informed surrogate of the local excitation field. Quantitative equivalence with a full high numerical aperture vectorial microscope model is not assumed.

For the problem considered here, the coordinate system is attached to the local specimen focal region. The plane $z = 0$ is the excitation beam-waist plane and is identified with the nominal specimen focal plane. The positive $z$-direction is chosen along the modeled forward propagation direction after the waist, as illustrated later in Fig. 2.

Accordingly, $A(\rho, z)$ denotes the local excitation field envelope at the object-space position $(\rho, z)$. In the excitation field problem, $z$ parameterizes propagation away from the prescribed waist. When the same field is used to construct the confocal PSF, $z$ specifies the axial displacement of a point fluorophore relative to the nominal specimen focal plane.

## *2.2. Computational domain and imposed conditions*

We consider a cylindrically symmetric region around the optical axis, extending radially to a distance $R$ and axially from the nominal specimen focal plane ($z = 0$) to a distance $L$. The corresponding computational domain is defined as

$$\Omega = \{(\rho, z) : 0 \leq \rho \leq R, \; 0 \leq z \leq L\}. \tag{5}$$

The plane $z = 0$ is also the input plane of the paraxial initial-value problem. The interval $0 \leq z \leq L$ therefore represents the positive-$z$, post-waist branch of the excitation field.

The PINN predicts only this one-sided branch. This is sufficient for the focal-plane confocal PSF $PSF_{\text{conf}}(x, y, 0)$ used in the two-dimensional image formation and deconvolution experiments. The computational domain does not represent the physical specimen-to-detector optical path and does not provide an independently predicted negative-$z$ branch.

At the input plane $z = 0$, the transverse excitation field envelope $A(\rho, 0)$, describing its radial distribution in the focal plane, is prescribed as a Gaussian with on-axis amplitude $E_0$ and width parameter $\omega_0$ [2],

$$A(\rho, 0) = E_0 \exp\left(-\frac{\rho^2}{\omega_0^2}\right). \tag{6}$$

To set the transverse scale of the reduced Gaussian model, $\omega_0$ is identified with the conventional diffraction-limited Airy-radius scale,

$$\omega_0 = 0.61 \, \frac{\lambda_{\text{ex}}}{NA}. \tag{7}$$

This choice is used only as a scale-setting convention [27] and should not be interpreted as an exact equivalence between the Gaussian width parameter $\omega_0$ and the first-zero radius of an Airy intensity pattern [3].

Eq. (6) represents a waist-plane condition rather than a field specified at a specimen surface upstream of the focus. During training, the condition is enforced through a weighted loss term and is therefore satisfied approximately rather than identically. For $z > 0$, the field evolution is determined by the paraxial equation and the transverse constraints.

At the outer radial boundary, a homogeneous Dirichlet condition is imposed,

$$A(R, z) = 0. \tag{8}$$

This condition provides a practical truncation of the radial computational domain. The choice of the radial extent is specified together with the computational scales later.

Axis regularity at $\rho = 0$ is enforced through

$$\partial_\rho A(0, z) = 0. \tag{9}$$

No condition is imposed at $z = L$. Because the paraxial Helmholtz equation is first order in $z$, the input condition at $z = 0$, together with the transverse conditions in $\rho$, defines the forward initial boundary value problem used in the present PINN formulation.

# 3. PINN formulation

A physics-informed neural network (PINN) represents the unknown solution field by a differentiable neural network whose parameters are determined by minimizing a loss that encodes the governing equation and imposed conditions [10,13]. In the present problem, the network approximates the complex paraxial field envelope without paired field or PSF targets.

## *3.1. Coordinate nondimensionalization*

To improve numerical conditioning, the network is trained on the normalized domain $[0, 1]^2$ through the coordinate transformations

$$\hat{\rho} = \frac{\rho}{R}, \qquad \hat{z} = \frac{z}{L}, \qquad \hat{A}(\hat{\rho}, \hat{z}) = A(R\hat{\rho}, L\hat{z}). \tag{10}$$

Here, $\hat{\rho}$ and $\hat{z}$ denote the corresponding dimensionless coordinates, while $\hat{A}(\hat{\rho}, \hat{z})$ denotes the complex field envelope expressed in these coordinates. The field amplitude itself is not rescaled.

Applying the chain rule to Eq. (4) gives

$$\left( \frac{\partial^2}{\partial \hat{\rho}^2} + \frac{1}{\hat{\rho}} \frac{\partial}{\partial \hat{\rho}} + i\beta \frac{\partial}{\partial \hat{z}} \right) \hat{A}(\hat{\rho}, \hat{z}) = 0, \tag{11}$$

with

$$\beta = 4\pi\kappa \frac{R^2}{L}. \tag{12}$$

The network receives $(\hat{\rho}, \hat{z})$ and returns the real and imaginary parts

$$\hat{A}(\hat{\rho}, \hat{z}) = \hat{u}(\hat{\rho}, \hat{z}) + i\hat{v}(\hat{\rho}, \hat{z}). \tag{13}$$

The normalized complex equation is enforced through its real and imaginary residual components, with all required derivatives evaluated by automatic differentiation [14]. To avoid the formal $1/\hat{\rho}$ singularity, the PDE residual is evaluated for $\hat{\rho} > 10^{-4}$, while axis regularity is imposed separately at $\hat{\rho} = 0$. The explicit component-wise PDE and condition residuals are given in Supplement 1.

## *3.2. Loss, architecture, and training*

The total training objective is

$$\mathcal{L} = w_{\text{PDE}}\mathcal{L}_{\text{PDE}} + w_{\text{IN}}\mathcal{L}_{\text{IN}} + w_{\text{BC}}\mathcal{L}_{\text{BC}} + w_{\text{AX}}\mathcal{L}_{\text{AX}}, \tag{14}$$

where the terms enforce the normalized PDE, the Gaussian waist-plane input condition, the outer radial boundary, and axis regularity, respectively. The PINN is a fully connected network with two inputs, four hidden layers of width 64 with tanh activations, and two outputs, giving 12.8K trainable parameters. The PINN is implemented using TorchPhysics, a PyTorch-based framework for solving partial differential equations using deep learning [12]. Fresh collocation points are sampled at each optimization step. Adam is used with learning rate $10^{-3}$ for 25,000 steps in double precision on an RTX 4070 Ti GPU [28,29]. The complete condition residuals, empirical $L^2$ loss definitions, and training details are provided in Supplement 1; the collocation counts and loss weights are summarized in Supplement 1, Table S1.

# 4. Microscope parameters and computational scales

Fig. 2 illustrates the schematic confocal microscope configuration associated with the reduced object-space model. The excitation beam at $\lambda_{\text{ex}}$ is focused into the specimen by an objective characterized by numerical aperture $NA$ and immersion-medium refractive index $n$. The excitation beam-waist plane defines the nominal specimen focal plane $z = 0$, and the positive $z$-direction extends along the modeled post-waist propagation region.

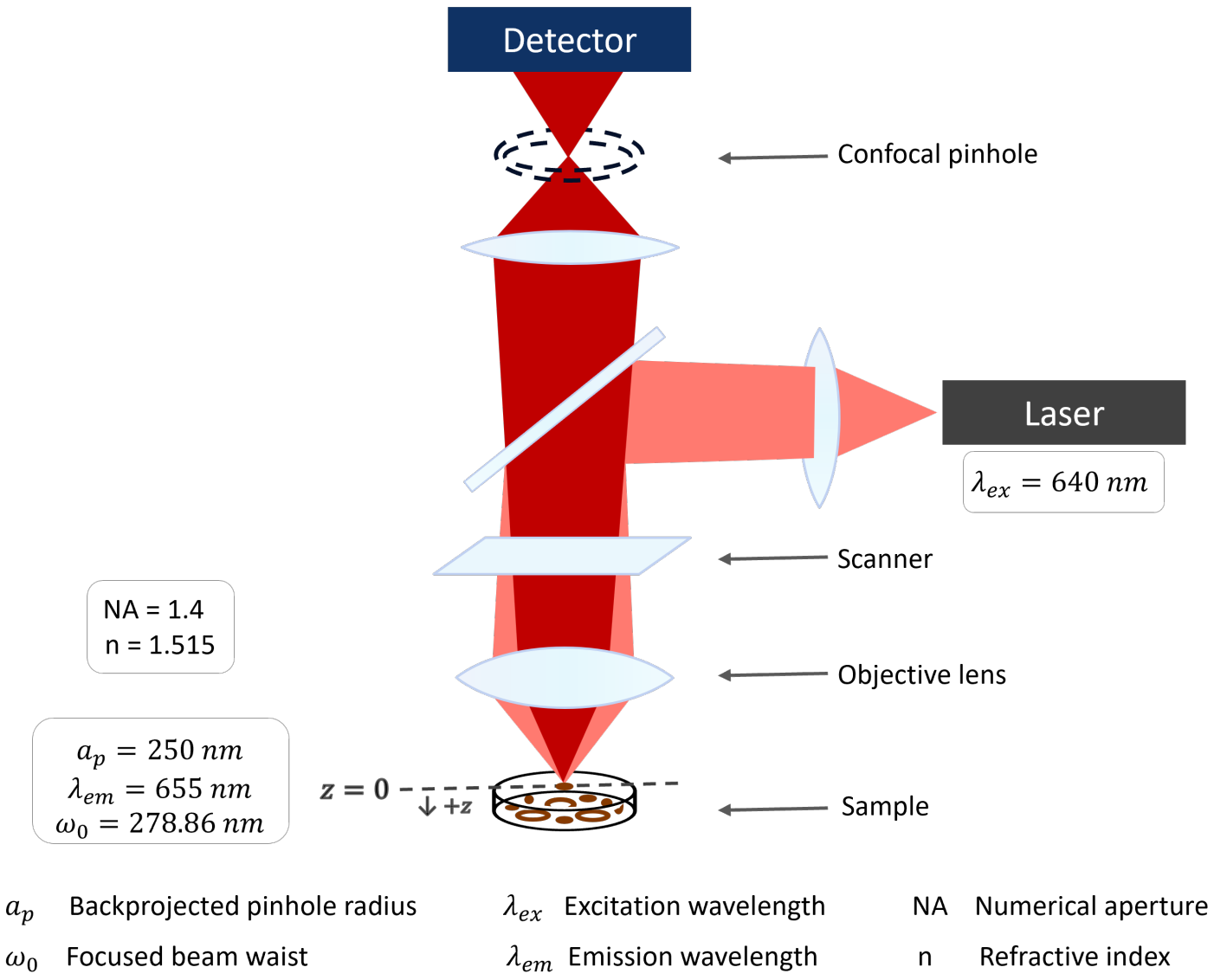

Fig. 2. Schematic confocal microscope configuration used in the reduced object-space model. The excitation wavelength is $\lambda_{\mathrm{ex}} = 640\,\mathrm{nm}$, with $NA = 1.4$ and $n = 1.515$. The focal plane is located at $z = 0$, with positive $z$ denoting post-waist propagation. The nominal emission wavelength is $\lambda_{\mathrm{em}} = 655\,\mathrm{nm}$, and $a_p = 250\,\mathrm{nm}$ is the backprojected pinhole radius used in the model.

Fluorescence emitted at $\lambda_{\mathrm{em}}$ is collected through the same objective, descanned, and imaged onto a confocal pinhole plane optically conjugate to the specimen focal plane. After transmission through the pinhole, the fluorescence propagates to the detector, where its power is recorded. In the present reduced formulation, the detector-side response is represented by an effective detection PSF under the matched illumination–detection approximation [18,20]. The pinhole dimensions are specified as backprojected object-space-equivalent quantities, consistently with the convention used in the Huygens reference simulation [6,30].

The Gaussian beam waist $\omega_0$, defined in Eq. (7), sets the transverse scale of the excitation field. The corresponding excitation wavenumber and Rayleigh length are

$$\kappa = \frac{n}{\lambda_{\mathrm{ex}}}, \qquad z_R = \pi\omega_0^2\kappa, \tag{15}$$

where $\omega_0$ and $z_R$ characterize the transverse and axial field scales, respectively [2].

The radial and axial extents of the computational domain are chosen as

$$R = 4\omega_0, \qquad L = 4z_R. \tag{16}$$

The radial extent places the outer boundary in the negligible tail of the prescribed Gaussian input profile at the waist plane. For $z > 0$, however, the field broadens as it propagates, and the imposed condition $A(R, z) = 0$ should therefore be interpreted as a numerical truncation of the radial domain rather than as an assertion that the propagated field vanishes at $\rho = R$ throughout the modeled axial range. The axial extent covers four Rayleigh lengths of the modeled post-waist field evolution. With these scale choices, the normalized coefficient introduced above, Eq. (12), reduces to $\beta = 16$, and the normalized input condition becomes

$$\hat{A}(\hat{\rho}, 0) = E_0 \exp(-16\hat{\rho}^2).$$

The adopted nondimensionalization therefore defines the same normalized initial boundary value problem whenever these scaling relations are used.

The pinhole quantities $d_p$, $a_p$, and $\mathcal{A}_p$ used throughout the subsequent formulation are specified in object-space-equivalent units. If $d_{p,\mathrm{phys}}$ denotes the physical diameter in the pinhole plane, then the corresponding backprojected diameter is

$$d_p = \frac{d_{p,\mathrm{phys}}}{M},$$

where $M$ is the lateral magnification between the specimen and pinhole planes. Because $d_p$ is supplied directly in backprojected units here, the magnification does not appear explicitly in the subsequent confocal-PSF formulation.

### 4.1. *Experimental setup and bead samples*

Confocal imaging was performed using an Abberior Infinity Line microscope (Abberior Instruments, Göttingen, Germany). The setup was configured with an Olympus IX83 microscope body and a 60× UPLXAPO60XO NA 1.4 oil-immersion objective (Evident), controlled by Imspector software (version 16.3.19713-w2408). Fluorescence was excited at 640 nm and detected between 650 and 763 nm, with $20 \times 20$ nm pixels and a 100 $\mu$m physical pinhole corresponding to approximately 1.01 Airy units. Bead images were acquired with a dwell time of 10 $\mu$s per pixel and detection gating disabled.

The PSF measured from the microscope was obtained from red fluorescent GATTA-Beads (Brightline, GATTAquant GmbH, Munich, Germany) with a reported diameter of 23 nm. The blue and green GATTA-bead configurations considered in Sec. 7 correspond to the excitation and emission wavelengths of the respective bead colors and are used as numerical settings only; no additional bead measurements were made for them.

The bead images were acquired in the confocal microscopy study reported in [31]. The same study also provided the Huygens-simulated PSF used as the computational reference. Neither reference PSF was used as a training target for the PINN. The acquisition of the measured PSF is also described in Supplement 1.

## 5. From the learned field to the effective confocal PSF

The direct output of the trained PINN is the complex excitation field envelope $\hat{A}(\hat{\rho}, \hat{z})$ expressed in the normalized spatial coordinates introduced in Eq. (10). These normalized coordinates are used for the PDE formulation and network optimization. After training, the learned field is expressed in physical object-space coordinates, allowing the confocal PSF to be constructed using the specified pinhole dimensions and analyzed in terms of its spatial sampling and lateral and axial widths. Neither the emitted fluorescence field nor the confocal PSF is supplied as a training target.

### 5.1. *PINN-derived excitation envelope*

After training, the network is evaluated on a $200 \times 200$ grid in $(\hat{\rho}, \hat{z})$, corresponding to 40,000 inference points. From the coordinate transformation defined in Eq. (10), $\hat{\rho} = \rho/R$ and $\hat{z} = z/L$. The learned excitation field envelope expressed in physical coordinates is therefore

$$A(\rho, z) = \hat{A}\left(\frac{\rho}{R}, \frac{z}{L}\right). \tag{17}$$

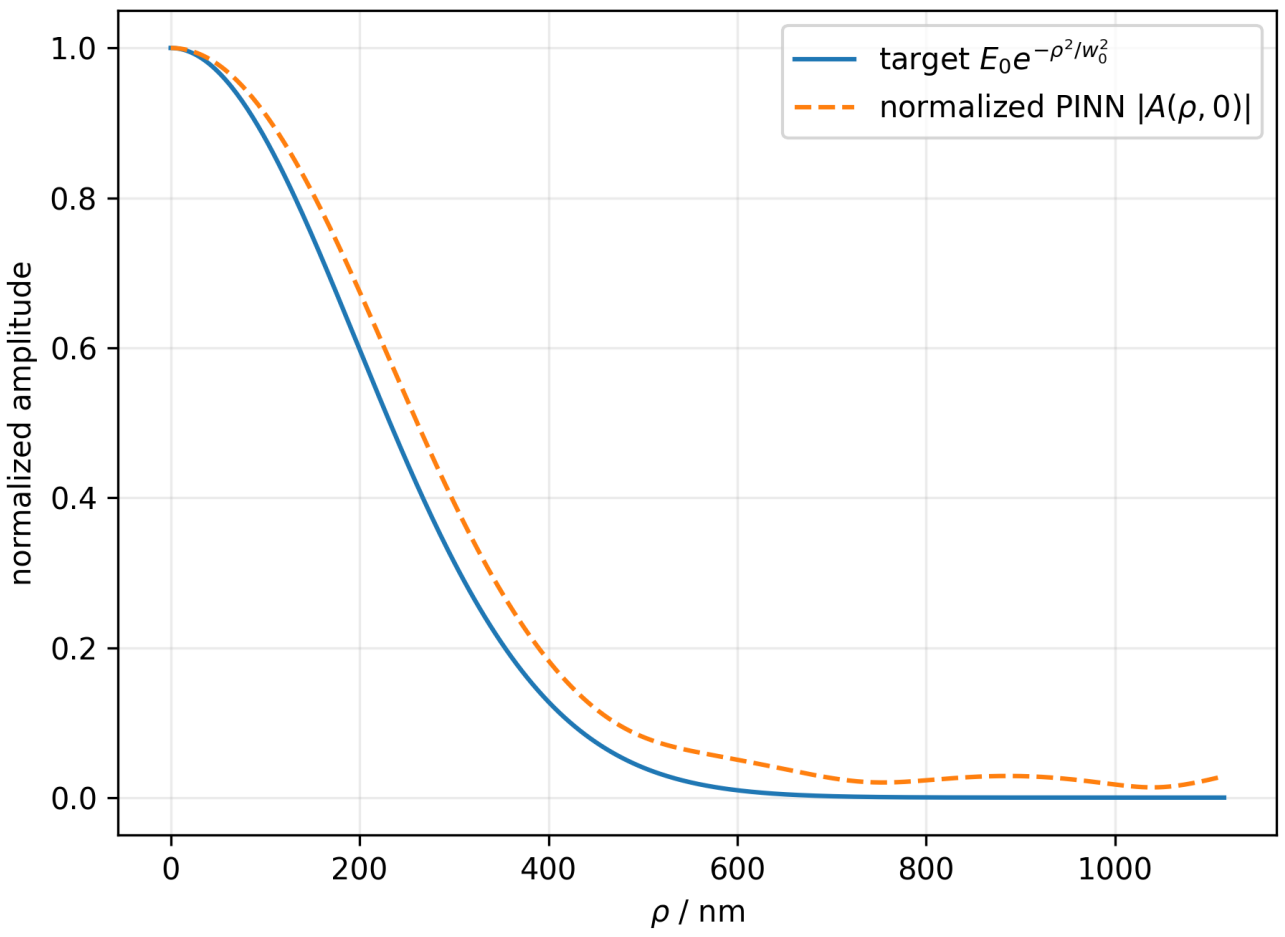

Fig. 3. Input-plane consistency check at $z = 0$. The peak-normalized PINN-evaluated envelope magnitude is compared with the prescribed Gaussian target $E_0 \exp(-\rho^2/\omega_0^2)$.

Because the nondimensionalization applies only to the spatial coordinates, the field amplitude is unchanged and no additional amplitude rescaling is required. Writing $A = u + iv$, the corresponding local excitation intensity is $|A|^2 = u^2 + v^2$.

As an input-plane consistency check, the trained network is evaluated at $z = 0$, and its peak-normalized envelope magnitude is compared with the Gaussian target in Eq. (6), as shown in Fig. 3. Because this profile is imposed through the training loss, the comparison measures satisfaction of the prescribed condition rather than an independently predicted focal-plane field.

The remaining difference between the network-evaluated profile and the prescribed target indicates finite accuracy of the soft-constrained optimization and may contribute to the focal-plane confocal width. For $z > 0$, the PINN provides the PDE-constrained excitation envelope evolution; supplementary longitudinal and transverse field visualizations are provided in Supplement 1, Fig. S1.

Because fluorescence excitation depends on the local illumination intensity, the illumination PSF is taken proportional to

$$PSF_{\mathrm{i}}(\rho, z) \propto |A(\rho, z)|^2 = u(\rho, z)^2 + v(\rho, z)^2. \tag{18}$$

The resulting illumination distribution is then used to construct the effective confocal PSF.

### 5.2. Effective confocal PSF used in this work

Let $\mathbf{r} = (\boldsymbol{\rho}, z)$ denote the object-space position of an ideal point fluorophore relative to the nominal specimen focus, where $\boldsymbol{\rho} = (x, y)$ is the transverse displacement and $z$ is the axial displacement from the specimen focal plane. The specimen focal plane and the detector-side pinhole plane are physically distinct but optically conjugate; therefore, $z$ is an object-space coordinate and does not represent propagation distance to the detector. The general fluorescence confocal image formation formulation, including the finite pinhole response and its small- and large pinhole limits, is provided in Supplement 1.

For the PINN-derived illumination PSF, the transverse normalization is evaluated numerically over the finite radial domain. Under axisymmetry,

$$\Omega_{\mathrm{i}}(z) \approx 2\pi \int_0^R PSF_{\mathrm{i}}(\rho, z)\rho \, d\rho, \tag{19}$$

Table 1. Nominal optical parameters and computational scales for the baseline red GATTA-bead PINN model. Pinhole dimensions are expressed in backprojected object-space units. The listed PSF sampling intervals apply to the measured and Huygens-simulated reference stacks, not the PINN inference grid.

| Quantity | Symbol | Value | Unit |
|---|---|---|---|
| Numerical aperture | $NA$ | 1.4 | – |
| Medium refractive index | $n$ | 1.515 | – |
| Excitation wavelength | $\lambda_{\text{ex}}$ | 640.0 | nm |
| Nominal emission wavelength | $\lambda_{\text{em}}$ | 655.0 | nm |
| Backprojected pinhole diameter | $d_p$ | 500.0 | nm |
| Backprojected pinhole radius | $a_p$ | 250.0 | nm |
| Backprojected pinhole area | $\mathcal{A}_p = \pi a_p^2$ | 196,349.54 | $\text{nm}^2$ |
| Gaussian beam waist | $\omega_0$ | 278.86 | nm |
| Excitation wavenumber | $\kappa = n/\lambda_{\text{ex}}$ | $2.367 \times 10^{-3}$ | $\text{nm}^{-1}$ |
| Rayleigh length | $z_R = \pi\omega_0^2\kappa$ | 578.29 | nm |
| Radial domain extent | $R = 4\omega_0$ | 1115.43 | nm |
| Axial domain extent | $L = 4z_R$ | 2313.16 | nm |
| PSF sampling interval in $x$ | $d_x$ | 20.0 | nm |
| PSF sampling interval in $y$ | $d_y$ | 20.0 | nm |
| PSF sampling interval in $z$ | $d_z$ | 170.938 | nm |

where $R$ is the radial extent of the evaluation domain.

The effective confocal PSF used in the present work is constructed under two approximations. First, the backprojected pinhole is treated in the small pinhole limit. Second, the detection response is approximated by the illumination response, such that $PSF_{\text{det}}(\boldsymbol{\rho}, z) \approx PSF_{\text{i}}(\boldsymbol{\rho}, z)$. Under these assumptions,

$$PSF_{\text{conf}}(\boldsymbol{\rho}, z) \approx \mathcal{A}_p \Omega_{\text{i}}^{-1}(z) PSF_{\text{i}}(\boldsymbol{\rho}, z)^2, \tag{20}$$

where $\mathcal{A}_p = \pi a_p^2$ is the area of the circular pinhole backprojected into object space. Equation (20) is the confocal-PSF expression used throughout the PINN calculations reported in this work.

Within the small pinhole approximation, the pinhole contributes only through the scalar factor $\mathcal{A}_p$; spatial averaging over the finite aperture is not modeled. Consequently, changing $a_p$ changes the scale of the unnormalized response but not the spatial shape or width of a peak- or unit-sum-normalized PSF. The matched illumination–detection approximation additionally neglects differences arising from the excitation and emission wavelengths, pupil functions, and detector-side optical paths. Thus, the PINN-derived PSF is a reduced-model prediction rather than a full wave-optical simulation of the microscope.

For the baseline red GATTA-bead calculation, the backprojected pinhole radius $a_p$ is specified by the computational parameters listed in Table 1. For the parameter variation study, it is scaled with the diffraction-limited detection length according to

$$a_p = 0.61 \frac{\lambda_{\mathrm{em}}}{NA}. \tag{21}$$

This convention keeps the pinhole radius proportional to the nominal detection scale. Under the adopted small pinhole approximation, however, this variation affects only the unnormalized amplitude and not the normalized PSF width.

For subsequent visualization and image formation calculations, the axisymmetric PINN-derived PSF is mapped onto Cartesian transverse coordinates using $\rho = \sqrt{x^2 + y^2}$. Details of the Cartesian reconstruction, including construction of two-sided lateral and axial visualizations, are provided in Supplement 1. Additional profiles and maps of the PINN-derived PSF, computed using the baseline red GATTA-bead microscope parameters listed in Table 1, are shown in Supplement 1, Figs. S2 and S3.

## 6. Confocal PSF for the red GATTA-bead configuration

We evaluate the focal-plane confocal PSF for the red GATTA-bead configuration [5], using the microscope parameters specified in Table 1.

### 6.1. PSF sources and their roles

To evaluate the PINN-derived confocal PSF against the PSF measured from the microscope and a wave-optical simulation, three PSFs are considered for the baseline red GATTA-bead configuration. These PSFs differ in how they are obtained:

- **Measured PSF:** The PSF measured from the microscope, determined from confocal fluorescence images of nominally 23 nm red GATTA-Beads. It provides an empirical estimate of the microscope's effective confocal PSF and is referred to as the measured PSF in the following.

- **Huygens-simulated PSF:** Generated using Huygens Professional with nominal optical parameters, providing a wave-optical computational reference.

- **PINN-derived PSF:** Constructed from the predicted excitation field using the reduced confocal model described in Sec. 5.

The microscope, acquisition settings, and bead samples used for the measured PSF are described in Sec. 4.1. Neither the measured nor the Huygens-simulated PSF was used as a training target for the PINN.

An additional analytical Gaussian reference is included in the lateral profile and FWHM comparison. It follows from the prescribed Gaussian waist-plane condition and the adopted confocal approximations, rather than from an independent microscope measurement or simulation. Only the measured, Huygens-simulated, and PINN-derived PSFs are used as kernels in the subsequent synthetic image formation and experimental-image deconvolution analyses.

### 6.2. Lateral PSF comparison

The focal-plane lateral profiles are compared using peak-centered intensity distributions and the lateral full width at half maximum (FWHM) [3,4].

For the analytical Gaussian reference, the corresponding closed-form lateral width is

$$\mathrm{FWHM}_{\mathrm{an}} = 0.61 \frac{\lambda_{\mathrm{ex}}}{NA} \sqrt{\ln 2} = 232.2 \text{ nm} \tag{22}$$

for $\lambda_{\text{ex}} = 640$ nm and $NA = 1.4$. The focal-plane analytical profile and its derivation are given in Supplement 1.

For quantitative comparison, the PINN-derived radial focal-plane PSF is mapped to a two-sided Cartesian lateral profile. The Huygens-simulated and measured profiles are extracted as horizontal lines through their respective intensity maxima and expressed in object-space coordinates using the calibrated sampling interval of 20 nm/pixel. The PINN-derived profile is sampled at the same 20 nm intervals. The radial-to-Cartesian construction and corresponding FWHM definition are described in Supplement 1.

Table 2. Peak-centered lateral FWHM comparison for the red GATTA-bead confocal PSFs. The analytical Gaussian value is obtained from Eq. (22); the measured, Huygens-simulated, and PINN-derived values are evaluated on the common 20 nm lateral sampling grid.

| Method | Lateral FWHM (nm) |
| --- | --- |
| Analytical Gaussian reference | 232 |
| Huygens-simulated PSF | 241 |
| PINN-derived PSF | 271 |
| Measured PSF | 304 |

For the measured, Huygens-simulated, and PINN-derived profiles, the half-maximum crossings nearest the central peak are estimated by linear interpolation between neighboring samples. The analytical Gaussian FWHM is instead obtained directly from the closed form expression in Eq. (22). The resulting lateral widths are summarized in Table 2.

The resulting profiles are compared in Fig. 4. Their lateral widths follow the ordering

$$\text{FWHM}_{\text{an}} < \text{FWHM}_{\text{sim}} < \text{FWHM}_{\text{PINN}} < \text{FWHM}_{\text{mes}}. \tag{23}$$

For this configuration and width metric, the PINN-derived FWHM is numerically closer to the measured value than either the analytical Gaussian or the Huygens-simulated FWHM. This closer agreement is specific to the present configuration and should not be interpreted as evidence that the PINN-derived model is physically more accurate than the Huygens simulation, since the focal-plane PINN field is constrained by the prescribed Gaussian waist condition used during training.

The PINN-derived FWHM is approximately 16.7% broader than the analytical Gaussian value. Since the analytical reference follows directly from the prescribed waist-plane condition, this difference is consistent with the finite accuracy with which the input condition is satisfied by the PINN, where it is enforced through a weighted loss term (soft constraint) [32].

The corresponding peak-centered two-dimensional ROIs for the measured, Huygens-simulated, and PINN-derived PSFs are shown in Fig. 5. The analytical Gaussian reference is included only in the one-dimensional profile and FWHM comparison. A common $21 \times 21$-pixel ROI is extracted around the maximum of each PSF after the PINN-derived radial PSF has been mapped onto the Cartesian sampling grid. The ROI images are independently peak-normalized and provide a qualitative comparison of the spatial extent and lateral structure of the three PSFs.

**Computational cost.** The evaluation times for the PINN-derived field and the Huygens reference PSF simulation are summarized in Table 3. After training, evaluation of the learned field on the reported inference grid requires 5.3 ms on an RTX 4070 Ti GPU. The corresponding Huygens PSF simulation required approximately 5–20 s on an RTX 4090 GPU.

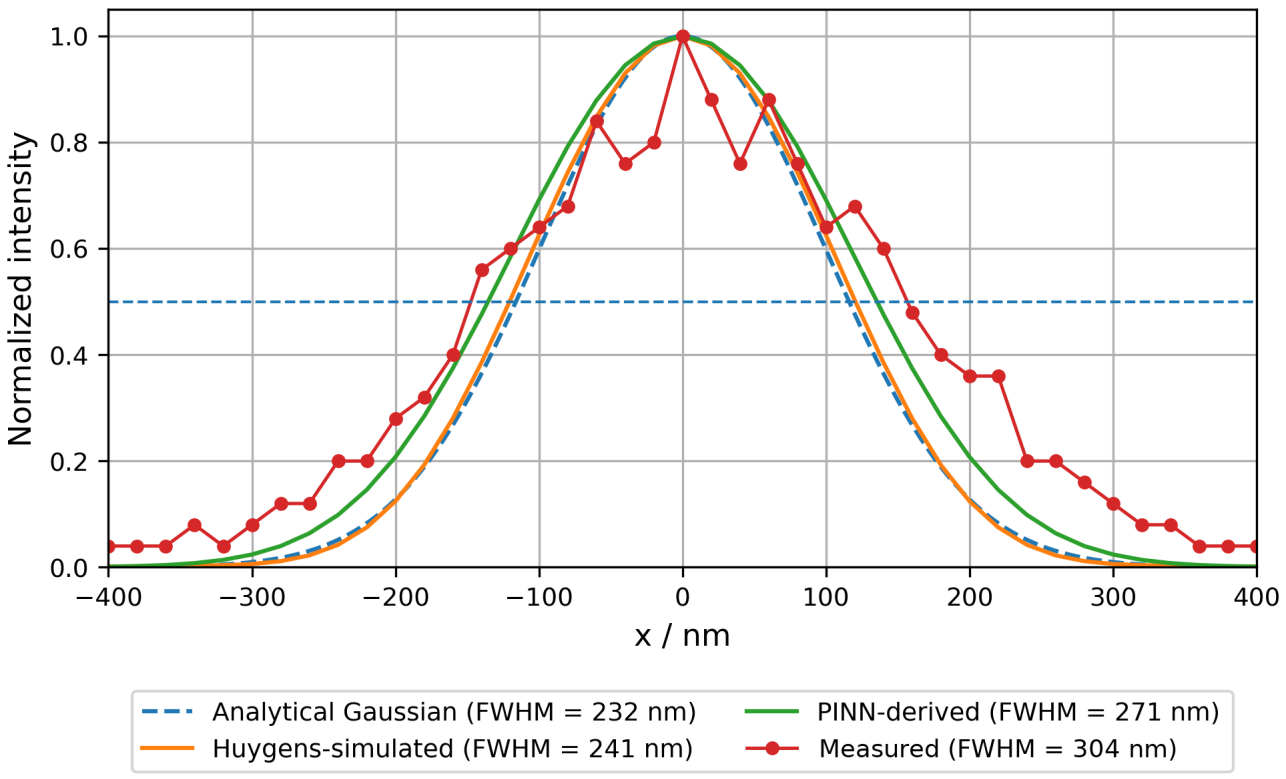

Fig. 4. Peak-normalized, peak-centered lateral PSF profiles for the red GATTA-bead configuration, expressed in object-space nanometers. The analytical Gaussian reference is evaluated from the closed form focal-plane profile derived in Supplement 1. The measured, Huygens-simulated, and PINN-derived profiles are shown at the common 20 nm sampling interval used for their numerical FWHM evaluation. The measured profile is shown directly from the sampled data without smoothing or model-based fitting; markers denote the measured samples, and neighboring samples are connected for visualization. The dashed horizontal line indicates the half-maximum level.

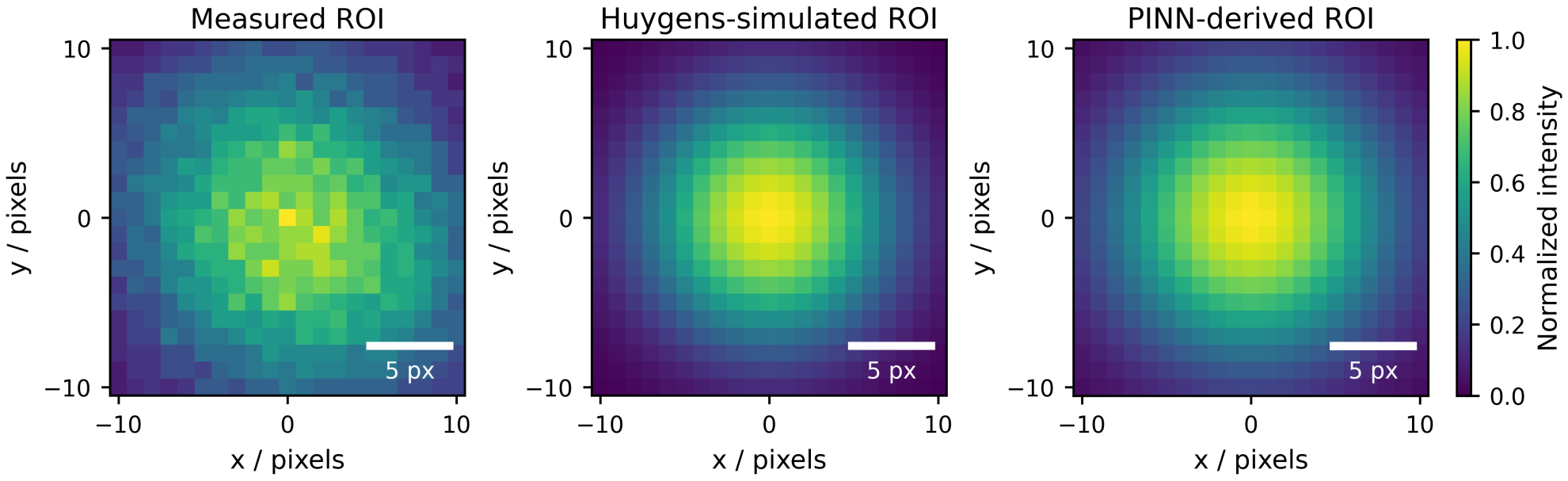

Fig. 5. Peak-normalized, peak-centered two-dimensional PSF comparison for the red GATTA-bead configuration using common $21 \times 21$-pixel ROIs. The panels are ordered as measured, Huygens-simulated, and PINN-derived.

These timings are not a strict like-for-like benchmark because the methods were executed on different hardware and do not provide identical levels of optical model fidelity. The PINN timing also excludes the one-time training cost and represents only post-training inference for the fixed optical configuration.

Table 3. Runtime comparison for the red GATTA-bead configuration. The PINN timing refers to post-training inference of the learned neural-field surrogate.

| Model | GPU | Runtime |
| --- | --- | --- |
| PINN | RTX 4070 Ti | 5.3 ms |
| Huygens PSF | RTX 4090 | 5–20 s |

The timing difference reflects the surrogate character of the trained PINN. Its principal computational advantage is the low cost of repeated field and derived PSF evaluation after training for a fixed optical configuration.

## 7. Numerical assessment of lateral resolution scaling under parameter variation

We next assess whether separately trained, fixed-parameter PINNs exhibit the expected lateral resolution trends under changes in the microscope parameters. This numerical parameter study considers only PINN-derived confocal PSFs, without additional experimental measurements or Huygens simulations. Comparisons with measured and Huygens-simulated PSFs are restricted to the baseline red GATTA-bead configuration in Sec. 6. For each configuration, the excitation beam waist $\omega_0$ is recomputed from $(\lambda_{\mathrm{ex}}, NA)$ according to Eq. (7), and the corresponding Rayleigh length $z_R$ and computational domain dimensions $R$ and $L$ are updated consistently. The resulting focal-plane PINN-derived PSF profiles are then expressed in object-space coordinates and compared across numerical aperture and excitation wavelength.

For each configuration, the backprojected pinhole radius is recomputed from $(\lambda_{\mathrm{em}}, NA)$ according to Eq. (21), with $\mathcal{A}_p = \pi a_p^2$. Under the adopted matched illumination–detection and small pinhole approximation, the focal-plane confocal PSF satisfies

$$PSF_{\mathrm{conf}}(\rho, 0) \approx \mathcal{A}_p \, \Omega_{\mathrm{i}}^{-1}(0) \, PSF_{\mathrm{i}}(\rho, 0)^2.$$

Both $\mathcal{A}_p$ and $\Omega_{\mathrm{i}}^{-1}(0)$ are spatially constant at the focal plane and therefore cancel when the profile is normalized by its maximum. Consequently, within the present approximation, the backprojected pinhole size changes the amplitude of the unnormalized response but does not independently alter the shape or width of the peak-normalized lateral PSF. A dependence of the normalized width on the finite pinhole diameter would require evaluation of the full finite aperture confocal expression given in Supplement 1.

The lateral FWHMs are extracted from the peak-normalized focal-plane profiles using the procedure described in Supplement 1; the reported values correspond to the full widths, $2\rho_{1/2}$.

The expected trend follows the standard diffraction-limited lateral resolution scaling [3,33],

$$\mathrm{FWHM}_x \propto \frac{\lambda_{\mathrm{ex}}}{NA}. \tag{24}$$

This relation is used as a scaling guideline rather than as an exact analytical expression for the trained PINN-derived confocal PSF. It predicts that increasing $NA$ should narrow the lateral response, whereas increasing $\lambda_{\mathrm{ex}}$ should broaden it.

For the numerical aperture variation, the excitation and emission wavelengths are fixed at the values corresponding to the baseline red GATTA-bead configuration,

$$\lambda_{\text{ex}} = 640 \text{ nm}, \qquad \lambda_{\text{em}} = 655 \text{ nm}.$$

The corresponding backprojected pinhole diameters and PINN-derived lateral FWHM values are summarized in Table 4.

Table 4. Backprojected pinhole diameters calculated from Eq. (21) and PINN-derived lateral FWHM values for the numerical aperture variation at fixed excitation and emission wavelengths of 640 nm and 655 nm, respectively.

| $NA$ | Backprojected pinhole diameter (nm) | PINN-derived lateral FWHM (nm) |
| --- | --- | --- |
| 0.8 | 999 | 470 |
| 1.0 | 799 | 417 |
| 1.2 | 666 | 326 |
| 1.4 | 571 | 271 |

The lateral response becomes progressively narrower as $NA$ increases. The PINN-derived FWHM decreases from 470 nm at $NA = 0.8$ to 271 nm at $NA = 1.4$, reproducing the expected monotonic dependence on numerical aperture.

For the wavelength variation, $NA = 1.4$ is held fixed while the excitation and emission wavelengths are varied across three configurations corresponding to blue, green, and red GATTA-bead configurations, as summarized in Table 5. These color labels refer to the wavelength settings used in the numerical PINN parameter study rather than to additional PSF measurements. The excitation wavelength sets the characteristic spatial scale of the focused excitation field. For the parameter sweep, the backprojected pinhole radius is scaled with the emission wavelength according to Eq. (21), thereby keeping the pinhole size proportional to the diffraction scale of the detection path.

Table 5. Backprojected pinhole diameters and PINN-derived lateral FWHM values for the blue, green, and red GATTA-bead wavelength configurations at fixed $NA = 1.4$.

| Configuration | $\lambda_{\text{ex}}$ (nm) | $\lambda_{\text{em}}$ (nm) | Backprojected pinhole diameter (nm) | PINN-derived lateral FWHM (nm) |
| --- | --- | --- | --- | --- |
| Blue | 488 | 520 | 453 | 201 |
| Green | 542 | 561 | 489 | 239 |
| Red | 640 | 655 | 571 | 271 |

The PINN-derived lateral FWHM increases from 201 nm for the blue configuration to 271 nm for the red configuration. This trend is consistent with the expected broadening of the confocal PSF with increasing excitation wavelength.

The red entry in Table 5 uses the backprojected pinhole diameter prescribed by Eq. (21), $d_p = 571$ nm, rather than the baseline model value $d_p = 500$ nm used for the baseline red GATTA-bead configuration. Under the present peak-normalized small pinhole approximation, this difference changes only the multiplicative scale of the unnormalized response and does not alter the reported lateral FWHM.

The corresponding focal-plane lateral profiles are shown in Fig. 6. The two-sided Cartesian profiles are reconstructed from the nonnegative radial solutions using the axisymmetric mapping introduced in Supplement 1.

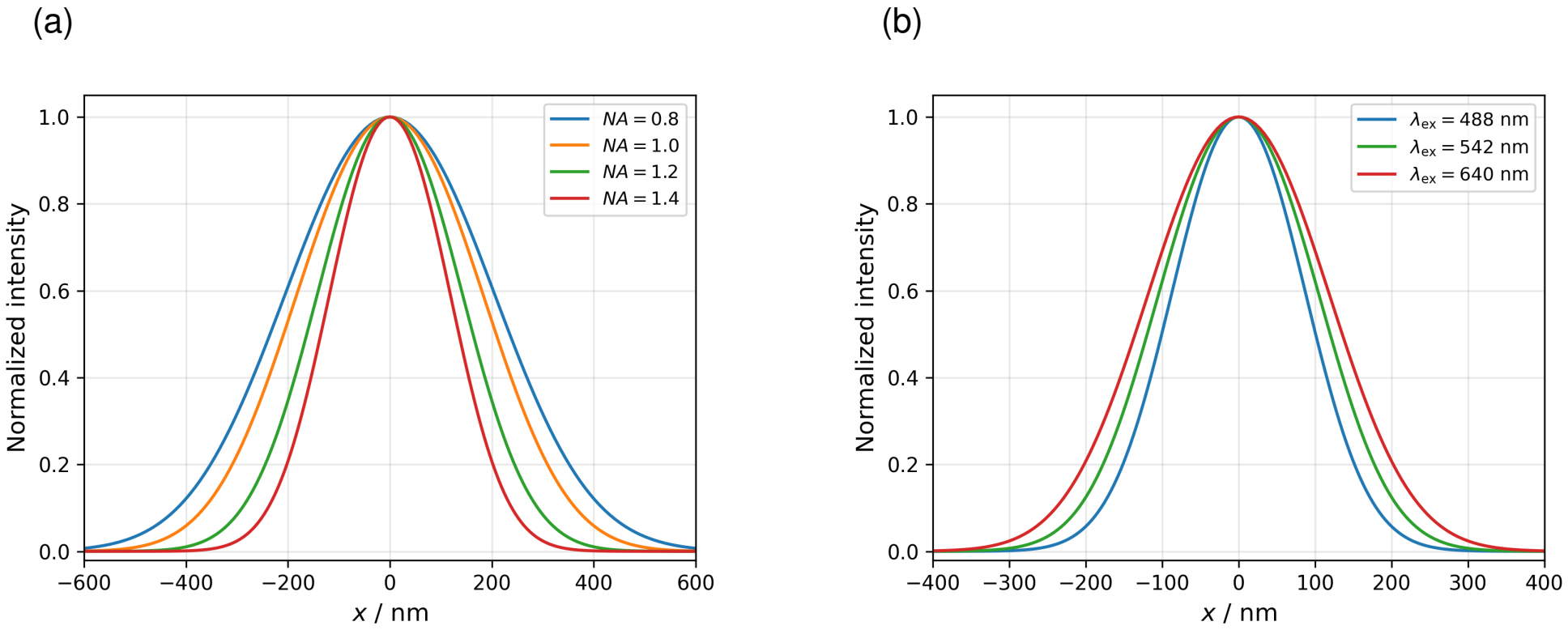

Fig. 6. Peak-normalized focal-plane lateral confocal PSF profiles under parameter variation. (a) Increasing $NA$ narrows the lateral response at fixed excitation and emission wavelengths. (b) Increasing $\lambda_{\mathrm{ex}}$ broadens the lateral response at fixed $NA = 1.4$. Each profile is obtained from a separately trained fixed-parameter PINN.

These numerical results show that the separately trained PINNs preserve the expected monotonic narrowing of the lateral response with increasing numerical aperture and its broadening with increasing excitation wavelength. Because the Gaussian beam waist is prescribed from the diffraction-limited scale for each configuration, these parameter sweeps primarily assess the consistency of the PINN-derived PSFs, physical coordinate scaling, and PSF-construction procedure. Each configuration is represented by a separately trained network; parameter generalization by a single PINN is therefore beyond the scope of the present fixed-parameter formulation.

## 8. Synthetic image formation with the PINN-derived confocal PSF

To assess how differences among the PSFs affect forward image formation, we convolve synthetic blobs, filaments, and networks [34] with the PINN-derived, Huygens-simulated, and measured PSFs. The resulting responses are compared using the PSF measured from the microscope as reference.

### *8.1. Forward image formation model*

Let $j \in \{\mathrm{mes}, \mathrm{sim}, \mathrm{PINN}\}$ denote the source of the confocal PSF, where “mes” denotes the PSF measured from the microscope and “sim” denotes the Huygens-simulated response. Because the synthetic objects are two-dimensional, the convolution kernel is obtained from the focal-plane section of each confocal PSF,

$$P_j[m,n] = PSF_{\mathrm{conf}}^{(j)}(x_m, y_n, 0), \qquad j \in \{\mathrm{mes}, \mathrm{sim}, \mathrm{PINN}\}, \tag{25}$$

where $m$ and $n$ denote the lateral pixel indices.

The peak-normalized PSFs used for profile comparison and FWHM estimation are not directly used for image convolution. Instead, each sampled focal-plane PSF is normalized to unit discrete sum,

$$\overline{P}_j[m,n] = \frac{P_j[m,n]}{\displaystyle\sum_{p,q} P_j[p,q]}, \qquad \sum_{m,n} \overline{P}_j[m,n] = 1. \tag{26}$$

This normalization places the three kernels on a common total signal scale. Consequently, differences between the resulting images primarily reflect differences in the spatial distributions of the PSFs rather than differences in their discrete sums.

Let $O[m,n]$ denote a synthetic fluorophore distribution normalized to the intensity range $[0,1]$. Under the thin object and laterally shift invariant approximation, the corresponding image is modeled by the discrete convolution

$$I_j[m,n] = \left(O * \overline{P}_j\right)[m,n], \qquad j \in \{\text{mes}, \text{sim}, \text{PINN}\}. \tag{27}$$

The response $I_{\text{mes}}$, obtained by convolution with the measured PSF, is used as the measured-PSF reference. It is a synthetic convolution response generated from the measured effective PSF and is not a directly acquired image of the synthetic object. The quantitative analysis therefore compares $I_{\text{sim}}$ and $I_{\text{PINN}}$ with $I_{\text{mes}}$ to determine which computational kernel more closely reproduces the response generated with the measured PSF.

Representative image formation results are shown in Fig. 7. The first column contains the input synthetic objects. The second, third, and fourth columns show the responses obtained using the measured, Huygens-simulated, and PINN-derived PSFs, respectively. Filament and network structures provide a particularly sensitive comparison because differences in PSF width and spatial shape affect apparent line thickness, local contrast, and the separation of adjacent features.

## *8.2. Quantitative comparison of synthetic image responses*

For each synthetic object, the responses generated using the PINN-derived and Huygens-simulated PSFs, $I_{\text{PINN}}$ and $I_{\text{sim}}$, are compared with the response obtained using the measured PSF, $I_{\text{mes}}$, which serves as the reference (Fig. 7). Agreement is quantified using the root mean square error (RMSE) and mean absolute error (MAE) [35], structural similarity index (SSIM) [36], and Pearson correlation coefficient [37]. RMSE and MAE measure pixel-wise discrepancies, with lower values indicating closer agreement. SSIM evaluates local luminance, contrast, and structural agreement, whereas the Pearson coefficient $r$ measures the linear correspondence between image intensity patterns. Higher SSIM and Pearson correlation values indicate closer agreement with the reference.

The metrics are computed directly from the unit-sum convolution outputs in Eq. (27), without additional image-wise peak or min–max normalization. Because the input objects take values in $[0,1]$ and the convolution kernels are nonnegative and normalized to unit sum, the SSIM data range is set to 1.

The metric distributions across the evaluated synthetic objects are shown in Fig. 8. Compared with the Huygens-simulated responses, the PINN-derived responses exhibit lower RMSE and MAE and higher SSIM and Pearson correlation relative to $I_{\text{mes}}$, indicating closer agreement with the image formation response generated using the measured PSF.

## *8.3. Relative agreement with the measured-PSF reference*

The relative agreement of the PINN-derived and Huygens-simulated responses with the measured-PSF reference is summarized separately for the error and similarity metrics because these quantities have different interpretations.

Following the use of relative error reductions for quantitative comparison in fluorescence-microscopy image restoration [38], for an error metric $M \in \{\text{RMSE}, \text{MAE}\}$, the relative error

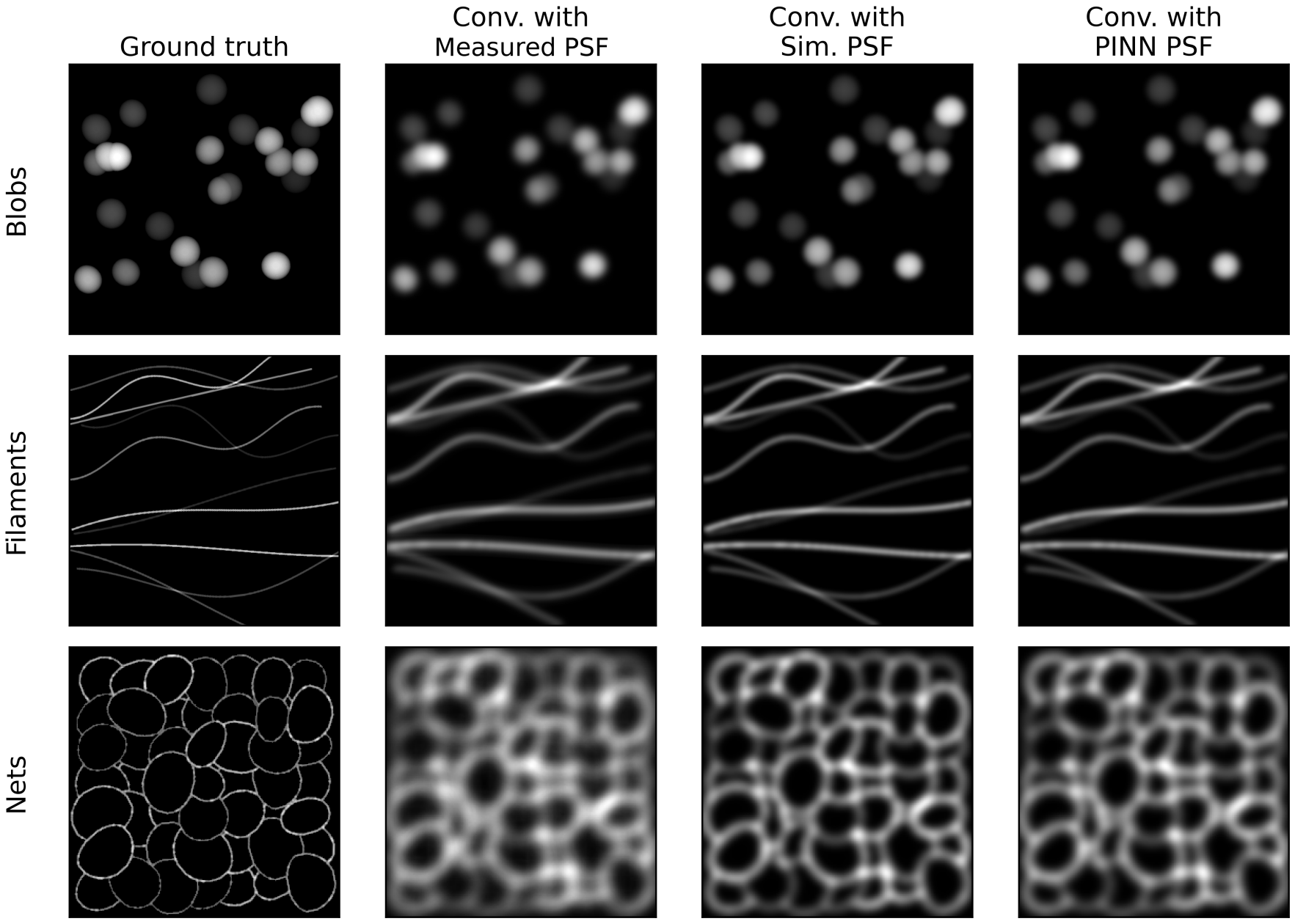

Fig. 7. Representative synthetic image formation results for blobs, filaments, and network structures. The first column shows the input synthetic objects. The second, third, and fourth columns show the corresponding responses obtained by convolution with the measured, Huygens-simulated, and PINN-derived confocal PSFs, respectively. The response generated with the measured PSF is used as the measured-PSF reference for the quantitative image comparison.

reduction is defined as

$$R_M = 100\frac{M(I_{\text{sim}}, I_{\text{mes}}) - M(I_{\text{PINN}}, I_{\text{mes}})}{M(I_{\text{sim}}, I_{\text{mes}})}. \tag{28}$$

A positive value of $R_M$ indicates a smaller discrepancy from the measured-PSF reference for the PINN-derived response than for the Huygens-simulated response.

For a similarity metric $M \in \{\text{SSIM}, r\}$, the corresponding similarity score difference is defined as

$$\Delta_M = M(I_{\text{PINN}}, I_{\text{mes}}) - M(I_{\text{sim}}, I_{\text{mes}}). \tag{29}$$

A positive value of $\Delta_M$ indicates closer agreement of the PINN-derived response with the measured-PSF reference, whereas a negative value indicates closer agreement of the Huygens-simulated response. The similarity score difference is reported directly on the native scale of the corresponding metric rather than as a relative percentage.

These quantities compare agreement with the measured effective response, which may include acquisition noise and system specific effects. They therefore do not quantify agreement with an ideal analytical response and should not be interpreted as measures of optical model completeness. The category-level results are shown in Fig. 9.

The PINN-derived PSF yields lower RMSE and MAE than the Huygens-simulated PSF for all three structure classes, with relative error reductions of approximately 22% for blobs and 31–33% for filaments and networks. Positive SSIM and Pearson correlation differences are also observed for all classes, with the largest SSIM difference for network structures.

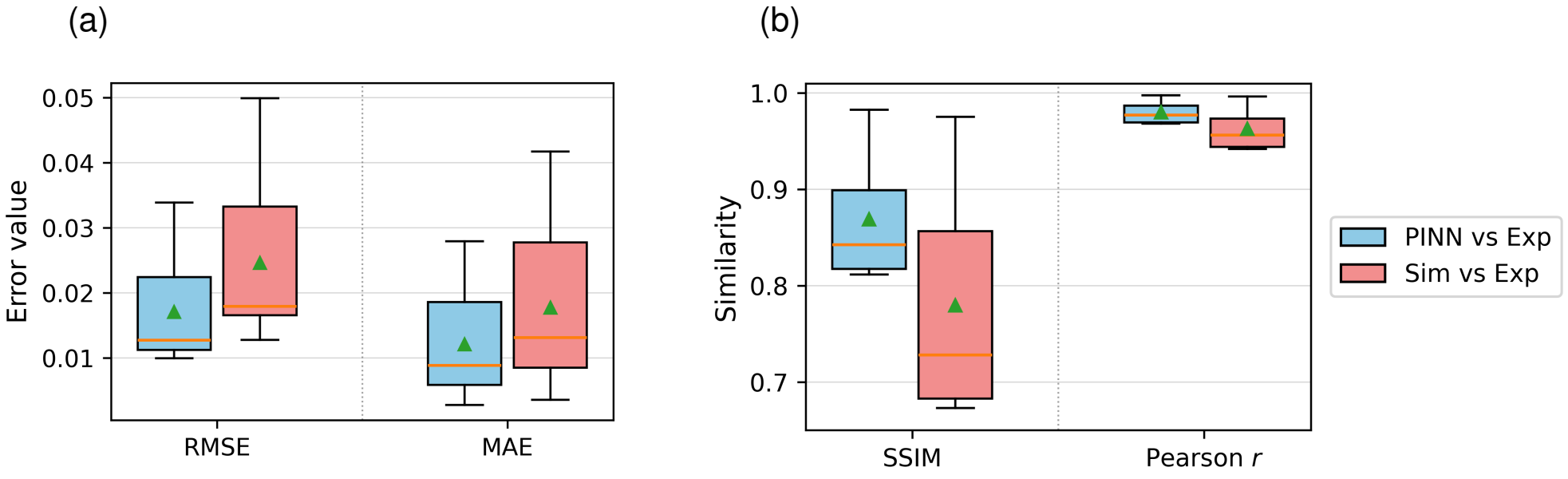

Fig. 8. Quantitative comparison of synthetic image responses generated using the PINN-derived and Huygens-simulated PSFs, with the response generated using the measured PSF as reference. (a) Pixel-wise errors measured by RMSE and MAE. (b) Structural similarity (SSIM) and Pearson correlation. Boxes indicate interquartile ranges, horizontal lines denote medians, triangles indicate means, and whiskers represent observed ranges.

The larger metric differences for filaments and networks suggest that extended and connected morphologies are more sensitive to differences in PSF width and spatial distribution, which affect apparent line thickness, local contrast, and separation of neighboring features.

Overall, within the adopted thin object and shift invariant model, the PINN-derived kernel more closely reproduces the response generated with the measured PSF than the Huygens-simulated kernel. This result supports its use as a fixed-configuration surrogate for forward image simulation while not implying greater optical model completeness than the Huygens formulation.

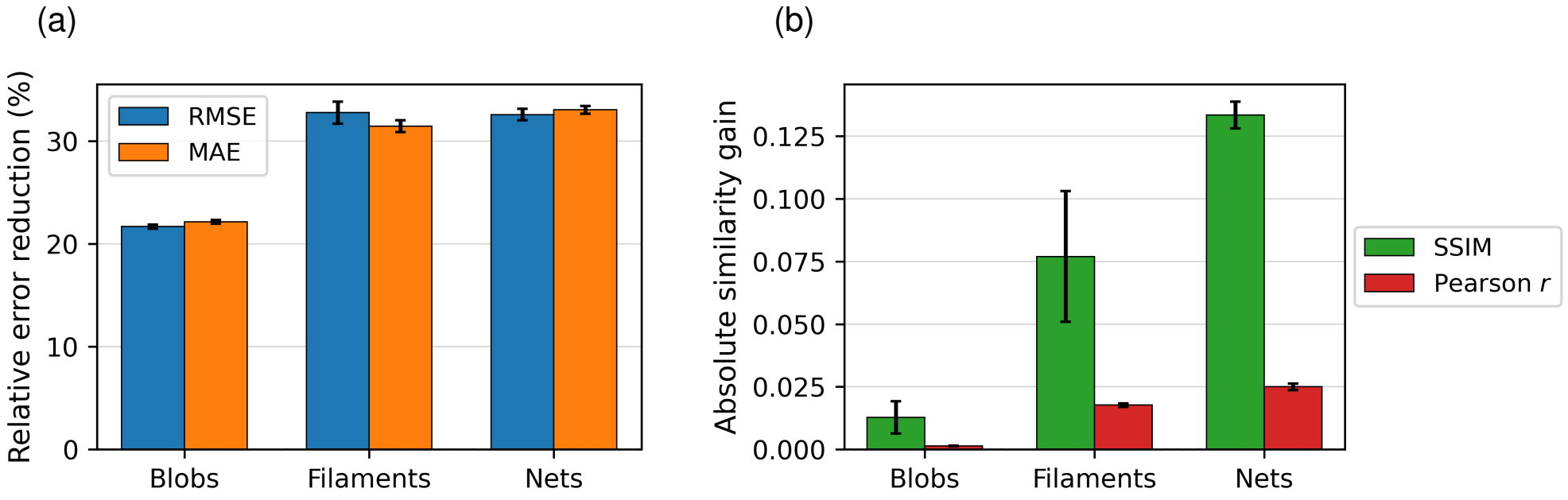

Fig. 9. Relative agreement of the PINN-derived and Huygens-simulated responses with the measured-PSF reference for blobs, filaments, and network structures. (a) Relative reduction in RMSE and MAE according to Eq. (28). (b) Direct difference in SSIM and Pearson correlation according to Eq. (29). Positive values indicate closer agreement of the PINN-derived response with the measured-PSF reference.

## 9. PINN-PSF-based deconvolution of experimental confocal images

The PINN-derived confocal PSF is finally evaluated as a deconvolution kernel for experimentally acquired confocal microscopy images. The analysis uses 46 confocal fluorescence images of mitochondria in human primary M2 monocyte-derived macrophages from the experimental dataset described in [31,39]. The preparation and characterization of human monocyte-derived macrophages are documented by Günther et al. [40], as further described in Supplement 1.

The experimentally acquired confocal images serve as the common observed inputs to all three deconvolution procedures. They are blurred measurements of the underlying fluorophore distributions and are therefore not treated as ground truth object images. The reconstruction obtained using the PSF measured from the microscope serves as the reference for comparing reconstructions obtained with the two computational PSFs.

Figure 10 shows the three observed confocal images used for the illustrative deconvolution examples in Fig. 13, in the same order. These images provide the experimental context for assessing the subsequent PSF-based reconstructions.

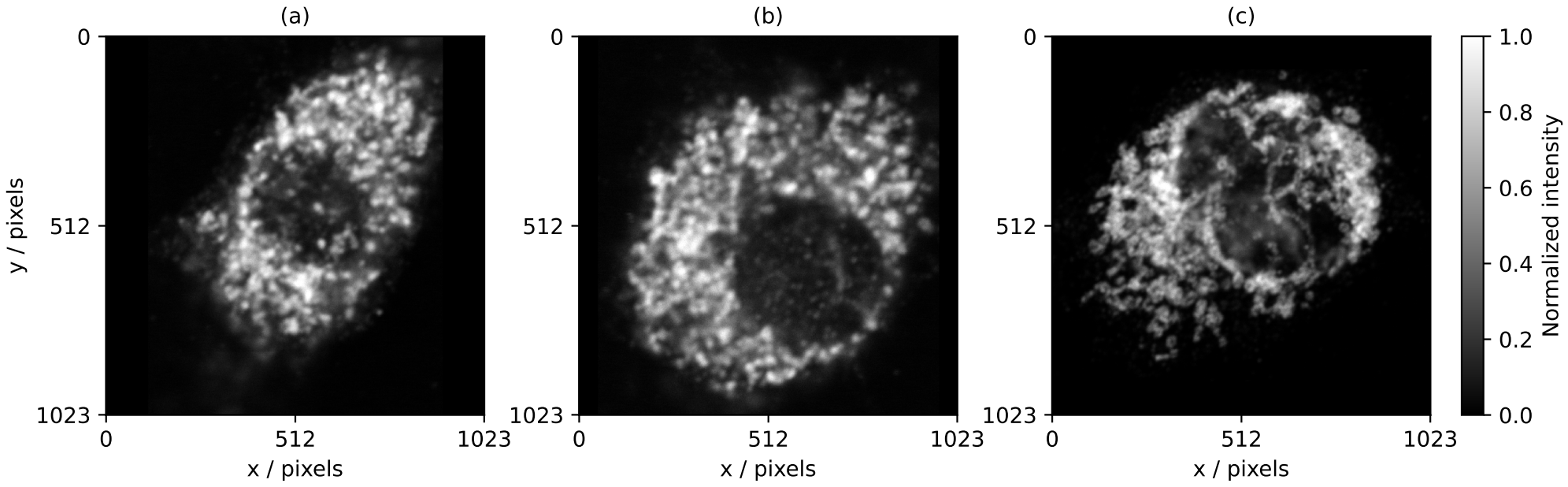

Fig. 10. Observed confocal fluorescence images of mitochondria in human primary M2 monocyte-derived macrophages before deconvolution. (a–c) Three representative experimental images shown without cropping or spatial filtering. Each image is independently normalized to its maximum intensity for visualization. The corresponding PSF-based reconstructions are shown in Fig. 13 in the same order.

## *9.1. Deconvolution procedure*

Let $I_{\text{obs}}^{(k)}[m,n]$ denote the $k$-th observed confocal image, with $k = 1, \ldots, 46$. The images are deconvolved using the same three focal-plane PSFs considered in the preceding analysis, $j \in \{\text{mes}, \text{sim}, \text{PINN}\}$. All kernels are constrained to be nonnegative, peak-centered, sampled on the same $41 \times 41$ lateral grid, and normalized to unit discrete sum according to Eq. (26).

The reconstruction obtained using kernel $\overline{P}_j$ is denoted by

$$\widehat{O}_j^{(k)} = \mathcal{D}_{\text{RL}}\left(I_{\text{obs}}^{(k)}; \overline{P}_j\right), \qquad j \in \{\text{mes}, \text{sim}, \text{PINN}\}, \tag{30}$$

where $\mathcal{D}_{\text{RL}}$ denotes Richardson–Lucy deconvolution. Thirty iterations are applied in all cases using identical numerical settings for the three kernels.

To compare morphology and relative spatial intensity independently of the recovered amplitude, each reconstruction is normalized by its maximum,

$$\widetilde{O}_j^{(k)}[m,n] = \frac{\widehat{O}_j^{(k)}[m,n]}{\max\limits_{p,q} \widehat{O}_j^{(k)}[p,q]}, \qquad 0 \leq \widetilde{O}_j^{(k)}[m,n] \leq 1. \tag{31}$$

The reconstruction obtained using the measured PSF, $\widetilde{O}_{\text{mes}}^{(k)}$, is used as the reference for the comparisons

$$\widetilde{O}_{\text{PINN}}^{(k)} \quad \text{vs.} \quad \widetilde{O}_{\text{mes}}^{(k)}, \qquad \widetilde{O}_{\text{sim}}^{(k)} \quad \text{vs.} \quad \widetilde{O}_{\text{mes}}^{(k)}.$$

This reference is experimentally calibrated but is not an independent ground truth reconstruction.

## *9.2. Quantitative image comparison*

Agreement with the measured-PSF reconstruction is quantified using the same four metrics introduced in Sec. 8: RMSE, MAE, SSIM, and the Pearson correlation coefficient $r$. RMSE and MAE measure pixel-wise disagreement, whereas SSIM and Pearson correlation characterize structural and spatial intensity agreement.

The metrics are computed directly from the independently max-normalized reconstructions in Eq. (31). RMSE and MAE are therefore expressed in normalized-intensity units, and the SSIM data range is fixed to 1. Because each reconstruction is normalized independently, the metrics do not evaluate differences in absolute recovered fluorescence amplitude.

The metric distributions over all 46 experimental images are shown in Fig. 11. Relative to the measured-PSF reconstruction, the PINN-derived reconstructions yield lower RMSE and MAE and higher SSIM and Pearson correlation than the Huygens-based reconstructions.

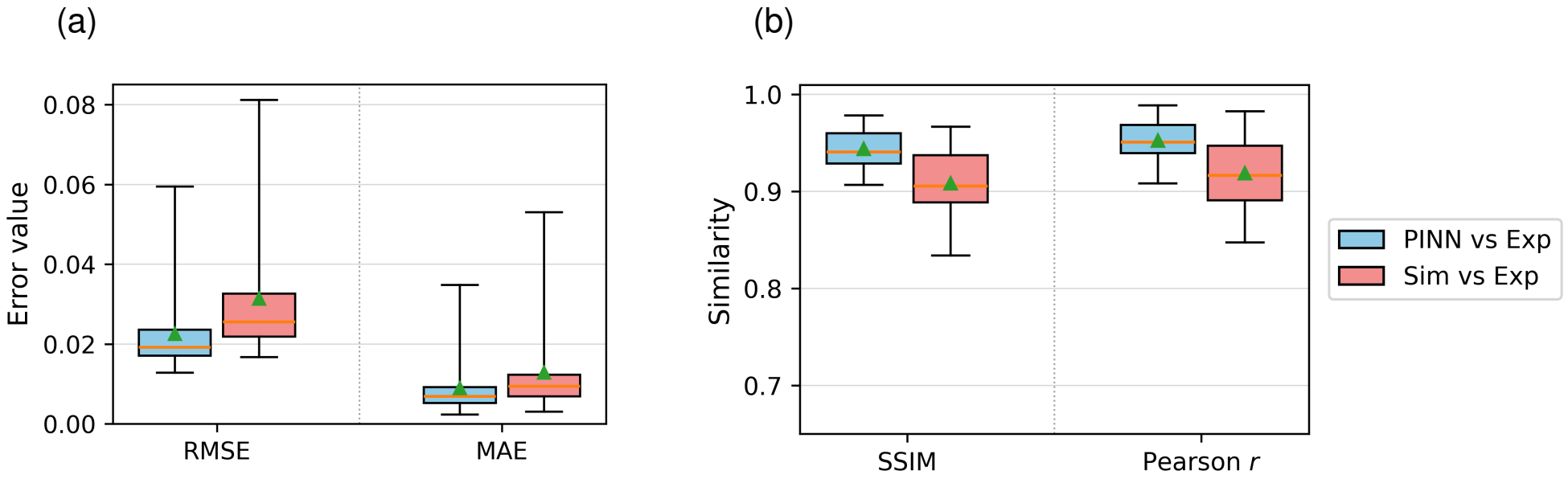

Fig. 11. Quantitative comparison of experimental-image deconvolutions obtained using the PINN-derived and Huygens-simulated PSFs, with the measured-PSF reconstruction as reference. (a) Pixel-wise errors measured by RMSE and MAE. (b) Structural similarity (SSIM) and Pearson correlation.

### 9.3. Relative agreement with the measured-PSF reconstruction

The relative agreement of the PINN-derived and Huygens-simulated reconstructions with the measured-PSF reconstruction is summarized using the same definitions introduced for the synthetic image formation analysis. Eq. (28) is applied image-wise to RMSE and MAE by replacing $I_j$ with $\widetilde{O}_j^{(k)}$, while Eq. (29) is applied image-wise to SSIM and Pearson correlation.

The resulting differences in agreement over the 46 experimental images are shown in Fig. 12. RMSE and MAE are reported as relative percentage reductions with respect to the Huygens-based reconstruction, whereas SSIM and Pearson correlation are reported as direct differences on their native similarity scales. Positive values indicate closer agreement of the PINN-derived reconstruction with the measured-PSF reconstruction.

Fig. 12 shows mean relative reductions of 25.9% in RMSE and 27.1% in MAE for the PINN-derived reconstructions compared with the Huygens-based reconstructions. These values are the means of the image-wise relative error reductions over the 46 images. The corresponding mean differences in SSIM and Pearson correlation are 0.036 and 0.034, respectively, on their native similarity scales. For every evaluated image, all four metrics indicate closer agreement of the PINN-derived reconstruction with the measured-PSF reconstruction.

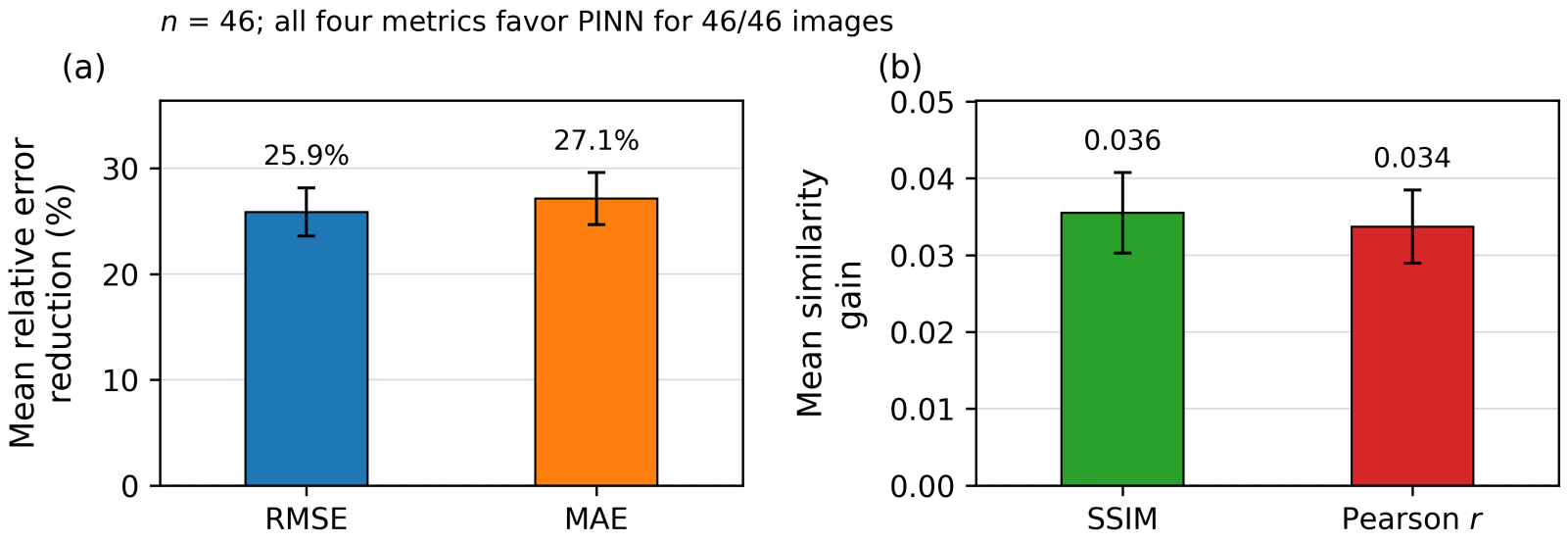

Fig. 12. Relative agreement of reconstructions obtained with the PINN-derived and Huygens-simulated PSFs with the measured-PSF reconstruction over 46 experimental confocal images. (a) Mean relative reduction in RMSE and MAE according to Eq. (28). (b) Mean direct difference in SSIM and Pearson correlation according to Eq. (29). Positive values indicate closer agreement of the PINN-derived reconstruction with the measured-PSF reconstruction.

### *9.4. Illustrative deconvolution examples*

Figure 13 shows three experimental images selected to illustrate cases in which the difference between the two computational PSF reconstructions is particularly pronounced. The examples correspond to the three largest positive differences between the PINN-derived and Huygens-simulated reconstructions according to an equal weight composite ranking based on RMSE, MAE, SSIM, and Pearson correlation. The ranking is used only for example selection; its definition and complementary low-separation examples are provided in Supplement 1. The dataset wide quantitative conclusions are based on the individual metric distributions over all 46 images reported above.

For the selected examples in Fig. 13, the absolute difference maps for the PINN-derived reconstructions generally exhibit lower intensities than the corresponding Huygens-based difference maps when displayed on the same row-wise color scale. This visual behavior is consistent with the lower RMSE and MAE values obtained for the PINN-derived reconstructions. These examples are illustrative only; the representative comparison is provided by the quantitative analysis over all 46 experimental images.

## 10. Discussion

The principal result of this study is that a physics-informed neural field, trained without measured PSF targets, can be used to construct a rapidly evaluable effective confocal PSF from a PDE-constrained excitation field. For the investigated microscope configuration, the PINN-derived PSF shows closer agreement with the PSF measured from the microscope than the Huygens-simulated PSF in the evaluated lateral FWHM and image-level comparisons. These findings extend physics-informed optical-field modeling from applications such as metasurface diffraction [15] to effective confocal PSF construction and image-level evaluation, supporting the PINN as a physics-constrained surrogate for a fixed optical configuration rather than a replacement for a more comprehensive wave-optical microscope model.

For the red GATTA-bead configuration, the PINN-derived lateral FWHM (271 nm) was 33 nm below the FWHM of the measured PSF (304 nm), while the Huygens-simulated value (241 nm) was 63 nm below it. This smaller difference does not imply greater physical completeness of the PINN formulation. Huygens provides a more comprehensive wave-optical description, whereas the present model relies on a scalar paraxial equation together with matched illumination–detection and small-pinhole approximations, neglecting vectorial and polarization-dependent effects relevant at high numerical aperture [41]. Differences among the three PSFs may therefore reflect both modeling assumptions and system-specific effects such as aberrations, alignment, and acquisition conditions that are not represented explicitly.

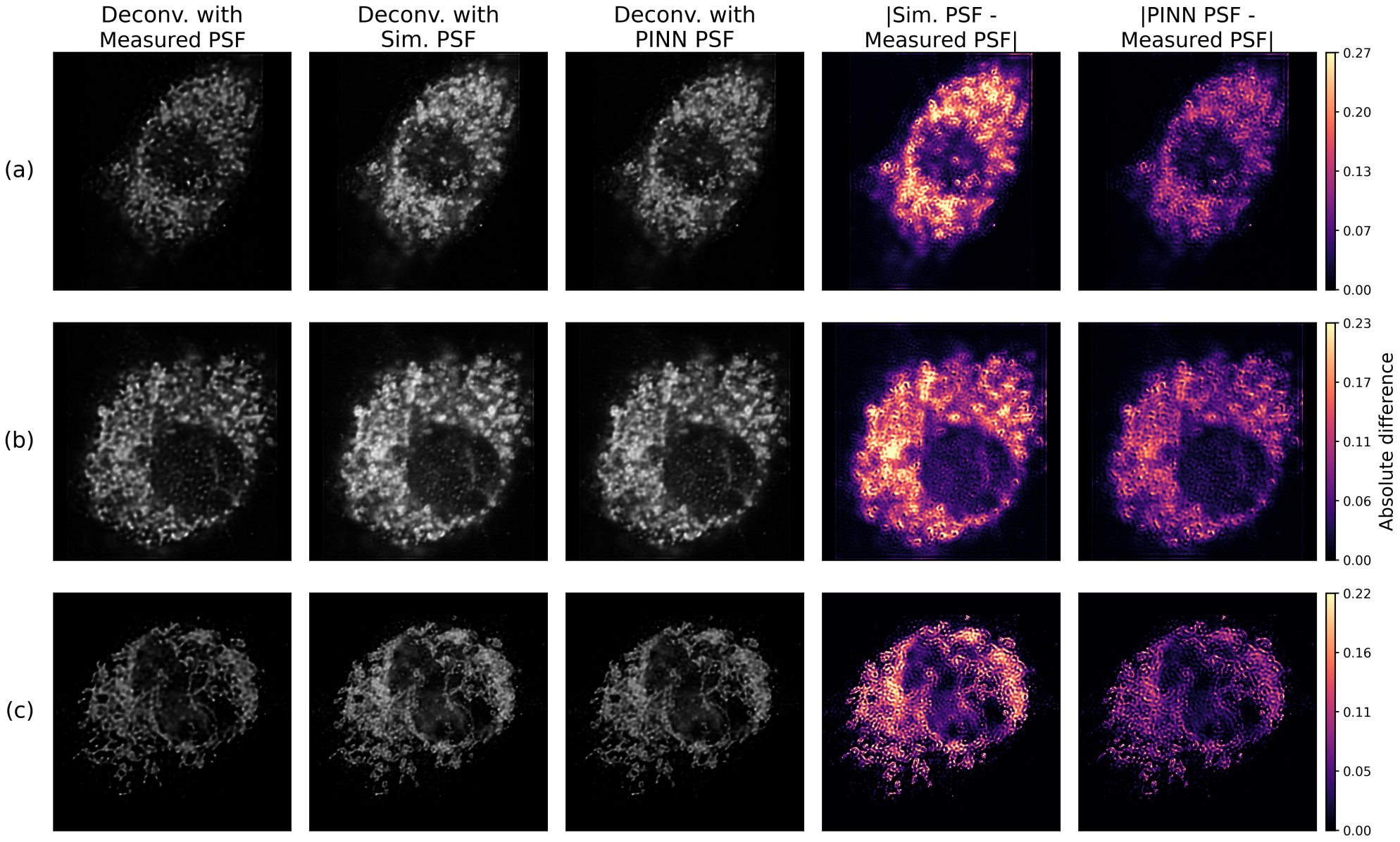

Fig. 13. Illustrative deconvolution results for three experimental confocal images showing the largest differences between the PINN-derived and Huygens-based reconstruction metrics. (a–c) Images corresponding to Fig. 10, in the same order. The first three columns show reconstructions using the measured, Huygens-simulated, and PINN-derived PSFs, respectively. The last two columns show absolute differences relative to the measured-PSF reconstruction. Within each row, reconstructions share a common intensity scale, as do the difference maps. Selection criteria are provided in Supplement 1.

The image-level analyses provide a consistent functional comparison. For the synthetic structures, the PINN-derived PSF produces convolution responses that are closer to those generated with the measured PSF than the corresponding Huygens-based responses. The larger metric differences observed for filament and network structures suggest greater sensitivity of extended morphologies to PSF width and spatial distribution. Similarly, for all 46 experimental images, deconvolution with the PINN-derived PSF produces reconstructions that agree more closely with the measured-PSF reconstruction according to RMSE, MAE, SSIM, and Pearson correlation. The measured-PSF reconstruction is used as a calibrated reference rather than independent ground truth; these comparisons therefore quantify relative agreement among PSF-dependent reconstructions rather than absolute recovery of the underlying fluorophore distribution. Complementary cases with the smallest composite score differences are provided in Supplement 1, Fig. S4, as diagnostic examples for conditions in which the distinction between the two computational kernels is least pronounced.

The parameter variation analysis provides an additional consistency check. Independently trained models preserve the expected narrowing of the lateral response with increasing numerical aperture and its broadening with increasing excitation wavelength. These results demonstrate consistency with the expected physical ordering, but not generalization across optical parameters, because a separate PINN is trained for each configuration. Generalization to unseen microscope configurations could be investigated using parameter-conditioned PINNs or neural operators, such as the Fourier neural operator and DeepONet [24, 25].

The trained PINN also provides a low post-training evaluation cost. Evaluation of the reported grid required 5.3 ms, compared with approximately 5–20 s for the Huygens calculation. This comparison is indicative rather than a controlled benchmark because the two methods were executed on different hardware, represent different levels of optical model fidelity, and the PINN timing excludes the one-time training cost. The principal computational benefit is therefore rapid repeated evaluation of the continuous field and derived PSF after training for a fixed optical configuration.

An important limitation concerns enforcement of the waist-plane input condition. The PINN-derived focal-plane FWHM is approximately 16.7% broader than the analytical value. Because the prescribed Gaussian field at $z = 0$ is imposed through a weighted loss rather than enforced exactly, this discrepancy may reflect finite training accuracy associated with soft constraint enforcement [32] and should not be interpreted as a propagation-induced correction. More generally, the present framework is limited by the scalar paraxial formulation, axial symmetry, matched illumination–detection, the small pinhole approximation, and the use of two-dimensional focal-plane kernels in the image-level analyses.

Future development can therefore proceed along two complementary directions. At the numerical level, exact enforcement of the prescribed input and boundary conditions [32], adaptive collocation sampling [16], improved loss balancing [17], increased network capacity, and extended optimization could improve solution accuracy within the present formulation. At the physical level, vectorial high-numerical-aperture propagation, finite pinhole integration, wavelength-dependent detection, aberration-aware formulations, three-dimensional PSFs, and more complete illumination and detection models could increase optical fidelity. These developments should be evaluated separately against analytical solutions of the adopted paraxial model, higher-fidelity wave-optical simulations, and measured PSFs so that numerical accuracy, physical fidelity, and agreement with the effective microscope response remain distinct assessment criteria.

## 11. Conclusion

A physics-informed neural network was used to approximate the axisymmetric paraxial excitation field and construct an effective object-space confocal PSF without measured PSF supervision. For the red GATTA-bead configuration, the PINN-derived lateral FWHM (271 nm) was 33 nm below the FWHM of the PSF measured from the microscope (304 nm), while the Huygens-simulated value (241 nm) was 63 nm below it.

Closer agreement with the measured-PSF reference was also observed in synthetic image formation and in Richardson–Lucy deconvolution of 46 experimental confocal images. Together with its low post-training evaluation cost, these results support the PINN as a rapidly evaluable, fixed-configuration surrogate for effective confocal PSF modeling and PSF-dependent image processing. Future work will address improved enforcement of the prescribed input and boundary conditions and extensions toward more complete vectorial, finite-pinhole, three-dimensional, and parameter-conditioned formulations.

**Acknowledgment.** This work is supported by the BMFTR, funding program Photonics Research Germany (FKZ: 13N15706 (LPI-BT2-FSU), FKZ: 13N15710 (LPI-BT3-FSU), FKZ: 13N15719 (LPI-BT5-FSU)) and is integrated into the Leibniz Center for Photonics in Infection Research (LPI). The LPI initiated by Leibniz IPHT, Leibniz-HKI, FSU Jena and Jena University Hospital is part of the BMFTR national roadmap for research infrastructures. The project is co-funded by the European Union (IBAIA, 101092723). CE greatly acknowledges financial support by the Deutsche Forschungsgemeinschaft (DFG, German Research Foundation; Germany´s Excellence Strategy – EXC 2051 – Project-ID 390713860; GRK M-M-M: GRK 2723/1 – 2023 – ID 444711651; RTG 3014 “PhInt - Photo-Polarizable Interfaces and Membranes” Project number 521747072), the Leibniz Association (Leibniz Collaborative Excellence Programme, project AMPel – project number K548/2023), the ESF Plus and the Free State of Thuringia (TAB; Multi-XUV / 2023

FGR 0054; InflamoDetect / 2025 FGR 0069), the innovation program by the German BMWi (ZIM; project 16KN070967 / Lab-on-a-chip SMARTIES). Further, this work is supported by the BMFTR (Federal Ministry of Research, Technology and Space), Photonics Research Germany (FKZ: 13N15713 / 13N15717) and is integrated into the Leibniz Center for Photonics in Infection Research (LPI, projects B04 and B05). The LPI initiated by Leibniz-IPHT, Leibniz-HKI, UKJ and FSU Jena is part of the BMFTR national roadmap for research infrastructures. A part of the project on which these results are based was funded by the Free State of Thuringia under the number 2018 IZN 0002 (Thimedop) and co-financed by funds from the European Union within the framework of the European Regional Development Fund (EFRE).”

**Disclosures.** The authors declare no conflicts of interest.

**Data availability.** Data underlying the results presented in this paper are not publicly available at this time but may be obtained from the authors upon reasonable request.

**Supplemental document.** See Supplement 1 for supporting content.

# Physics-informed neural modeling of confocal point spread functions for image formation and deconvolution: supplement

F. Z. Goffi,[1,2,*] M. Soltaninezhad,[1,2] E. Corbetta,[1,2] F. P. Larios,[3,4] P. M. Jordan,[5,6] O. Werz,[5,6] C. Eggeling,[3,4,6] and T. Bocklitz[1,2]

[1] *Department Photonic Data Science, Leibniz Institute of Photonic Technology, Jena, Germany*
[2] *Workgroup Photonic Data Science, Institute of Physical Chemistry and Abbe Center of Photonics, Friedrich Schiller University Jena, Germany*
[3] *Institute of Applied Optics and Biophysics, Friedrich Schiller University Jena, Germany*
[4] *Department of Biophysical Imaging, Leibniz Institute of Photonic Technology, Jena, Germany*
[5] *Department of Pharmaceutical/Medicinal Chemistry, Institute of Pharmacy, Friedrich Schiller University Jena, Germany*
[6] *Jena Center for Soft Matter (JCSM), Friedrich Schiller University Jena, Germany*
[*] *fatima.goffi@leibniz-ipht.de*

This supplemental document provides expanded mathematical and computational details supporting the paper. It contains the full PINN residual and loss formulation, collocation and training settings, additional excitation-field visualizations, the general fluorescence-confocal formulation and adopted confocal approximations, numerical PSF reconstruction and FWHM extraction details, analytical Gaussian-beam references, measured PSF acquisition details, experimental macrophage preparation and fluorescence imaging information, and the composite-score definition with complementary deconvolution examples.

## 1. Detailed PINN formulation and training

### 1.1. Normalized governing equation

The governing equation is the axisymmetric paraxial Helmholtz equation [1],

$$\left( \frac{\partial^2}{\partial \rho^2} + \frac{1}{\rho} \frac{\partial}{\partial \rho} + i4\pi\kappa \frac{\partial}{\partial z} \right) A(\rho, z) = 0, \tag{S1}$$

for $0 \leq \rho \leq R$ and $0 \leq z \leq L$. Using the dimensionless variables

$$\hat{\rho} = \frac{\rho}{R}, \qquad \hat{z} = \frac{z}{L}, \qquad \hat{A}(\hat{\rho}, \hat{z}) = A(R\hat{\rho}, L\hat{z}), \tag{S2}$$

the equation becomes

$$\left( \frac{\partial^2}{\partial \hat{\rho}^2} + \frac{1}{\hat{\rho}} \frac{\partial}{\partial \hat{\rho}} + i\beta \frac{\partial}{\partial \hat{z}} \right) \hat{A}(\hat{\rho}, \hat{z}) = 0, \qquad \beta = 4\pi\kappa \frac{R^2}{L}. \tag{S3}$$

For the adopted domain extents $R = 4\omega_0$ and $L = 4z_R$, with $z_R = \pi\kappa\omega_0^2$, the dimensionless coefficient reduces to $\beta = 16$.

### 1.2. Residual formulation

With

$$\hat{A}(\hat{\rho}, \hat{z}) = \hat{u}(\hat{\rho}, \hat{z}) + i\,\hat{v}(\hat{\rho}, \hat{z}), \tag{S4}$$

the dimensionless paraxial equation gives the real-valued PDE residuals

$$\mathcal{R}_{\mathrm{PDE}}^{(u)}(\hat{\rho},\hat{z}) = \frac{\partial^2 \hat{u}}{\partial \hat{\rho}^2} + \frac{1}{\hat{\rho}}\frac{\partial \hat{u}}{\partial \hat{\rho}} - \beta \frac{\partial \hat{v}}{\partial \hat{z}}, \tag{S5}$$

$$\mathcal{R}_{\mathrm{PDE}}^{(v)}(\hat{\rho},\hat{z}) = \frac{\partial^2 \hat{v}}{\partial \hat{\rho}^2} + \frac{1}{\hat{\rho}}\frac{\partial \hat{v}}{\partial \hat{\rho}} + \beta \frac{\partial \hat{u}}{\partial \hat{z}}. \tag{S6}$$

The required derivatives are evaluated by automatic differentiation [2]. To exclude the formal singularity at the axis, the PDE residuals are evaluated over

$$\Omega_{\varepsilon} = (\varepsilon, 1) \times (0, 1), \qquad \varepsilon = 10^{-4}, \tag{S7}$$

while axis regularity is imposed separately at $\hat{\rho} = 0$.

The residuals associated with the input, outer boundary, and axis regularity conditions are

$$\mathcal{R}_{\mathrm{IN}}^{(u)}(\hat{\rho}) = \hat{u}(\hat{\rho}, 0) - E_0 \exp\left[-\frac{(R\hat{\rho})^2}{\omega_0^2}\right], \qquad \mathcal{R}_{\mathrm{IN}}^{(v)}(\hat{\rho}) = \hat{v}(\hat{\rho}, 0), \tag{S8}$$

$$\mathcal{R}_{\mathrm{BC}}^{(u)}(\hat{z}) = \hat{u}(1, \hat{z}), \qquad \mathcal{R}_{\mathrm{BC}}^{(v)}(\hat{z}) = \hat{v}(1, \hat{z}), \tag{S9}$$

$$\mathcal{R}_{\mathrm{AX}}^{(u)}(\hat{z}) = \partial_{\hat{\rho}} \hat{u}(0, \hat{z}), \qquad \mathcal{R}_{\mathrm{AX}}^{(v)}(\hat{z}) = \partial_{\hat{\rho}} \hat{v}(0, \hat{z}). \tag{S10}$$

### 1.3. Loss function

The PINN is trained by minimizing a weighted sum of mean squared residuals, written here in terms of empirical $L^2$ norms over the sampled collocation sets. Let $\mathcal{X}_{\mathrm{PDE}}$, $\mathcal{X}_{\mathrm{IN}}$, $\mathcal{X}_{\mathrm{BC}}$, and $\mathcal{X}_{\mathrm{AX}}$ denote the sampled points in the interior, at the input plane, at the outer radial boundary, and on the symmetry axis, respectively. For a scalar function $g$ evaluated on a finite set $\mathcal{X}$, we define the empirical $L^2$ norm by

$$\|g\|_{L^2(\mathcal{X})}^2 = \frac{1}{|\mathcal{X}|} \sum_{\mathbf{x} \in \mathcal{X}} |g(\mathbf{x})|^2. \tag{S11}$$

The total loss is then

$$\mathcal{L} = w_{\mathrm{PDE}}\, \mathcal{L}_{\mathrm{PDE}} + w_{\mathrm{IN}}\, \mathcal{L}_{\mathrm{IN}} + w_{\mathrm{BC}}\, \mathcal{L}_{\mathrm{BC}} + w_{\mathrm{AX}}\, \mathcal{L}_{\mathrm{AX}}, \tag{S12}$$

with

$$\mathcal{L}_{\mathrm{PDE}} = \|\mathcal{R}_{\mathrm{PDE}}^{(u)}\|_{L^2(\mathcal{X}_{\mathrm{PDE}})}^2 + \|\mathcal{R}_{\mathrm{PDE}}^{(v)}\|_{L^2(\mathcal{X}_{\mathrm{PDE}})}^2, \tag{S13}$$

$$\mathcal{L}_{\mathrm{IN}} = \|\mathcal{R}_{\mathrm{IN}}^{(u)}\|_{L^2(\mathcal{X}_{\mathrm{IN}})}^2 + \|\mathcal{R}_{\mathrm{IN}}^{(v)}\|_{L^2(\mathcal{X}_{\mathrm{IN}})}^2, \tag{S14}$$

$$\mathcal{L}_{\mathrm{BC}} = \|\mathcal{R}_{\mathrm{BC}}^{(u)}\|_{L^2(\mathcal{X}_{\mathrm{BC}})}^2 + \|\mathcal{R}_{\mathrm{BC}}^{(v)}\|_{L^2(\mathcal{X}_{\mathrm{BC}})}^2, \tag{S15}$$

$$\mathcal{L}_{\mathrm{AX}} = \|\mathcal{R}_{\mathrm{AX}}^{(u)}\|_{L^2(\mathcal{X}_{\mathrm{AX}})}^2 + \|\mathcal{R}_{\mathrm{AX}}^{(v)}\|_{L^2(\mathcal{X}_{\mathrm{AX}})}^2. \tag{S16}$$

Thus, the loss penalizes violations of the normalized paraxial equation in the interior of the domain, together with violations of the imposed input plane, outer boundary, and axis regularity conditions. In deep learning terminology, these empirical $L^2$ contributions correspond to mean squared error (MSE) terms over the respective sample sets.

### 1.4. Network architecture and training setup

The PINN is implemented as a fully connected feed forward neural network that maps the normalized coordinates $(\hat{\rho}, \hat{z})$ to the real and imaginary parts of the field, $(\hat{u}, \hat{v})$. The architecture consists of an input layer of size 2, four hidden layers of width 64, and an output layer of size 2.

All hidden layers use tanh activations. This choice is well suited to the present problem because the PDE residual involves first- and second order derivatives, which require sufficiently smooth network outputs. The resulting model contains 12.8K trainable parameters.

At each optimization step, fresh collocation points are sampled uniformly from the corresponding parts of the normalized domain. The numbers of sampled points and the associated loss weights are summarized in Table S1.

Table S1. Numbers of collocation samples drawn per optimization step and loss weights used during PINN training.

| Term | Samples per optimization step | Weight |
|---|---|---|
| PDE interior | $N_{\mathrm{PDE}} = 25{,}000$ | $w_{\mathrm{PDE}} = 1$ |
| input plane condition | $N_{\mathrm{IN}} = 8{,}000$ | $w_{\mathrm{IN}} = 50$ |
| Outer boundary | $N_{\mathrm{BC}} = 5{,}000$ | $w_{\mathrm{BC}} = 10$ |
| Axis regularity | $N_{\mathrm{AX}} = 5{,}000$ | $w_{\mathrm{AX}} = 10$ |

The larger input condition weight was used to prioritize reproduction of the prescribed waist-plane field, while the boundary and axis terms were assigned intermediate weights. These values were held fixed for the reported runs. Because all constraints are imposed through a composite soft-constraint loss, their relative weights control the balance between satisfaction of the governing equation and agreement with the prescribed input and boundary conditions.

Optimization is performed with Adam [3,4], using a learning rate of $10^{-3}$ for 25,000 training steps. All reported runs were performed in double precision on an RTX 4070 Ti GPU to improve numerical stability when evaluating the PDE residuals and the required first- and second order derivatives.

## 2. Additional PINN excitation-field visualization

The PINN represents the axisymmetric excitation field only for $\rho \geq 0$. For visualization, the learned field is mapped to Cartesian coordinates using $A(x, z) = A(|x|, z)$ and $A(x, y, z) = A(\sqrt{x^2 + y^2}, z)$. The longitudinal and transverse excitation envelope sections used to inspect the learned positive-$z$ propagation are shown in Fig. S1.

## 3. Fluorescence-confocal image formation and pinhole approximations

For completeness, the effective confocal PSF used in the main article is introduced here from the general object-space fluorescence-confocal image-formation model [1, Sec. 14.3]. Let $\mathbf{r} = (\boldsymbol{\rho}, z)$ denote the object-space position relative to the nominal specimen focus, where $\boldsymbol{\rho} = (x, y)$ is the transverse displacement and $z$ is the axial specimen displacement.

The illumination intensity is written as

$$I_{\mathrm{i}}(\mathbf{r}) = \Phi_{\mathrm{i}}\, \Omega_{\mathrm{i}}^{-1}(z)\, PSF_{\mathrm{i}}(\mathbf{r}), \tag{S17}$$

where $\Phi_{\mathrm{i}}$ is the incident illumination power and

$$\Omega_{\mathrm{i}}(z) = \int_{\mathbb{R}^2} PSF_{\mathrm{i}}(\boldsymbol{\rho}, z)\, d^2\boldsymbol{\rho} \tag{S18}$$

is the transverse illumination normalization factor.

The corresponding fluorescence emission per unit depth is

$$F(\mathbf{r}) = \sigma_f I_{\mathrm{i}}(\mathbf{r}) C(\mathbf{r}), \tag{S19}$$

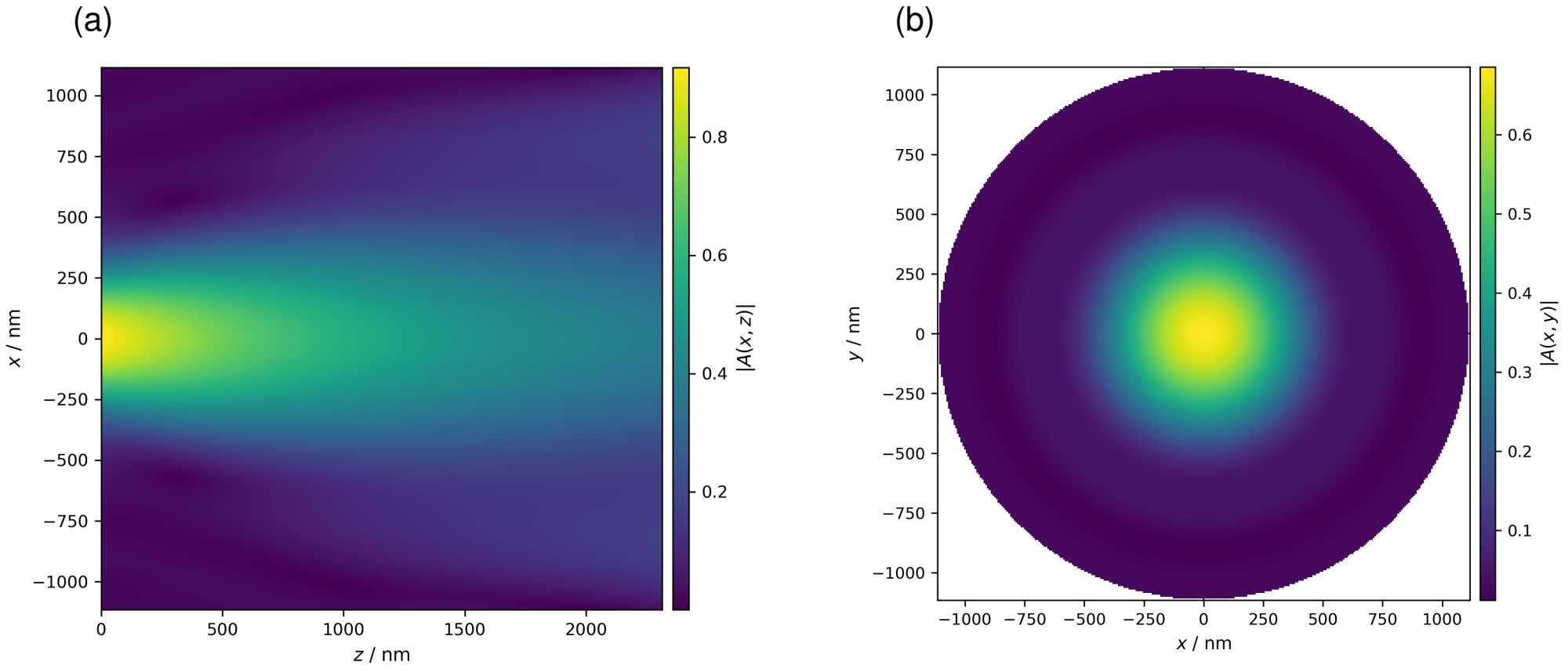

Fig. S1. Two-dimensional sections of the PINN-derived excitation envelope magnitude. (a) Longitudinal section at $y = 0$, showing beam spreading along the modeled positive-$z$ branch. (b) Transverse section at one Rayleigh length, showing the axisymmetric field distribution.

where $C(\mathbf{r})$ is the fluorophore concentration and $\sigma_f$ is the excitation cross-section.

Let $P_{\mathrm{pin}}(\boldsymbol{\rho})$ denote the transmission function of the detector pinhole backprojected into object space, and let $PSF_{\mathrm{det}}(\boldsymbol{\rho}, z)$ denote the detection PSF. The general effective confocal response is

$$PSF_{\mathrm{conf}}(\boldsymbol{\rho}, z) = \Omega_{\mathrm{i}}^{-1}(z)\, PSF_{\mathrm{i}}(\boldsymbol{\rho}, z) \int_{\mathbb{R}^2} P_{\mathrm{pin}}(\boldsymbol{\rho}')\, PSF_{\mathrm{det}}(\boldsymbol{\rho}' - \boldsymbol{\rho}, z)\, d^2\boldsymbol{\rho}'. \tag{S20}$$

Thus, in the general formulation, the confocal response combines the illumination distribution with the finite-aperture spatial averaging of the detection response.

For an object-space scanning displacement $\mathbf{r}_s = (\boldsymbol{\rho}_s, z_s)$, the detected fluorescence power can be expressed as

$$\Phi(\boldsymbol{\rho}_s, z_s) = \sigma_f \Phi_{\mathrm{i}} \int_{\mathbb{R}^2} \int_{\mathbb{R}} PSF_{\mathrm{conf}}(\boldsymbol{\rho}, z)\, C(\boldsymbol{\rho} + \boldsymbol{\rho}_s, z + z_s)\, d^2\boldsymbol{\rho}\, dz. \tag{S21}$$

The two-dimensional convolution and deconvolution experiments reported in the main article use only the focal-plane section $PSF_{\mathrm{conf}}(\boldsymbol{\rho}, 0)$ of this effective object-space response.

### 3.1. Small pinhole approximation used in this work

For an ideal circular pinhole with backprojected object-space radius $a_p$, the transmission function is

$$P_{\mathrm{pin}}(\boldsymbol{\rho}) = \begin{cases} 1, & |\boldsymbol{\rho}| \leq a_p, \\ 0, & \text{otherwise}, \end{cases} \tag{S22}$$

and its area is

$$\mathcal{A}_p = \int_{\mathbb{R}^2} P_{\mathrm{pin}}(\boldsymbol{\rho})\, d^2\boldsymbol{\rho} = \pi a_p^2. \tag{S23}$$

In the small pinhole limit, the transmission function is approximated by

$$P_{\mathrm{pin}}(\boldsymbol{\rho}') \approx \mathcal{A}_p\, \delta^2(\boldsymbol{\rho}'), \tag{S24}$$

where $\delta^2$ denotes the two-dimensional Dirac delta distribution. Substitution of Eq. (S24) into Eq. (S20) gives

$$PSF_{\mathrm{conf}}(\boldsymbol{\rho}, z) \approx \mathcal{A}_p\, \Omega_{\mathrm{i}}^{-1}(z)\, PSF_{\mathrm{i}}(\boldsymbol{\rho}, z)\, PSF_{\mathrm{det}}(-\boldsymbol{\rho}, z). \tag{S25}$$

For a transversely symmetric detection response, $PSF_{\mathrm{det}}(-\boldsymbol{\rho}, z) = PSF_{\mathrm{det}}(\boldsymbol{\rho}, z)$. The model used in this study additionally adopts the matched illumination–detection approximation

$$PSF_{\mathrm{det}}(\boldsymbol{\rho}, z) \approx PSF_{\mathrm{i}}(\boldsymbol{\rho}, z). \tag{S26}$$

Applying these assumptions to Eq. (S25) yields

$$PSF_{\mathrm{conf}}(\boldsymbol{\rho}, z) \approx \mathcal{A}_p \, \Omega_{\mathrm{i}}^{-1}(z) \, PSF_{\mathrm{i}}(\boldsymbol{\rho}, z)^2. \tag{S27}$$

Equation (S27) is the effective confocal-PSF expression used for the PINN calculations in the paper.

Under this approximation, the finite pinhole is represented only through the scalar area factor $\mathcal{A}_p$, rather than through explicit spatial averaging of the detection PSF. Consequently, after peak or unit-sum normalization, $\mathcal{A}_p$ does not alter the spatial shape or width of the PSF.

The matched illumination–detection approximation further neglects differences arising from the excitation and emission wavelengths, pupil functions, and detector-side optical paths. These approximations distinguish the PINN-derived confocal PSF from the Huygens reference, which retains a more comprehensive wave-optical treatment of detection and finite-pinhole effects.

### 3.2. Large-pinhole limit

For comparison, if the pinhole is large relative to the transverse extent of the detection PSF, its transmission function may instead be approximated by $P_{\mathrm{pin}}(\boldsymbol{\rho}) \approx 1$. Equation (S20) then reduces to

$$PSF_{\mathrm{conf}}(\boldsymbol{\rho}, z) \approx \frac{\Omega_{\mathrm{det}}(z)}{\Omega_{\mathrm{i}}(z)} PSF_{\mathrm{i}}(\boldsymbol{\rho}, z), \tag{S28}$$

where

$$\Omega_{\mathrm{det}}(z) = \int_{\mathbb{R}^2} PSF_{\mathrm{det}}(\boldsymbol{\rho}, z) \, d^2\boldsymbol{\rho}. \tag{S29}$$

In this limit, the pinhole provides little spatial filtering and the confocal response approaches an illumination-limited, widefield-like response. This regime is included only as a theoretical limiting case and is not used in the calculations reported in the main article. The small pinhole expression in Eq. (S27) is the model used for the numerical PSF reconstruction described next.

## 4. Numerical reconstruction and additional confocal-PSF visualizations

The PINN-derived confocal PSF is axisymmetric and is defined for $\rho \geq 0$. Two-sided lateral profiles are reconstructed according to

$$PSF_{\mathrm{conf}}(x, z) = PSF_{\mathrm{conf}}(|x|, z), \tag{S30}$$

while transverse sections are obtained from

$$PSF_{\mathrm{conf}}(x, y, z) = PSF_{\mathrm{conf}}\left(\sqrt{x^2 + y^2}, z\right). \tag{S31}$$

When a two-sided axial profile is required for visualization, the positive-$z$ response is mirrored according to

$$PSF_{\mathrm{conf}}(\rho, -z) = PSF_{\mathrm{conf}}(\rho, z). \tag{S32}$$

This axial extension follows from the adopted homogeneous, waist-centered symmetry and is not an independently predicted negative-$z$ PINN result.

## *4.1. Lateral FWHM extraction from the radial PINN-derived PSF*

The PINN-derived focal-plane confocal PSF is initially represented by the one-sided radial profile $PSF_{\mathrm{conf}}(\rho, 0)$, with $\rho \geq 0$. For comparison with the Cartesian lateral profiles of the Huygens-simulated and measured PSFs, the radial profile is mapped to the corresponding two-sided lateral profile using Eq. (S30).

Let $\rho_{1/2}$ denote the positive radial position at which the focal-plane PSF reaches half of its peak value,

$$PSF_{\mathrm{conf}}(\rho_{1/2}, 0) = \frac{1}{2} PSF_{\mathrm{conf}}(0, 0). \tag{S33}$$

Because the reconstructed lateral profile is symmetric about $x = 0$, its half-maximum crossings occur at $x = \pm\rho_{1/2}$. The corresponding lateral full width at half maximum is therefore

$$\mathrm{FWHM}_x = 2\rho_{1/2}. \tag{S34}$$

For the numerical comparison reported in the paper, the PINN-derived profile is sampled at the same 20 nm lateral interval as the Huygens-simulated and measured profiles. The Huygens-simulated and measured lateral profiles are extracted as horizontal lines through their respective intensity maxima and expressed in object-space coordinates. For each of these three sampled profiles, the half-maximum crossings nearest the central peak are estimated by linear interpolation between neighboring samples. The analytical Gaussian reference is treated separately because its lateral FWHM is available directly from the closed form expression given later in Sec. 5.

## *4.2. Additional confocal-PSF visualizations*

For the baseline red GATTA-bead configuration, the effective confocal PSF is peak-normalized for visualization. Figure S2 shows the positive-$z$ on-axis response, $PSF_{\mathrm{conf}}(0, z)$, together with the one-sided focal-plane radial profile, $PSF_{\mathrm{conf}}(\rho, 0)$. Figure S3 shows the corresponding positive-$z$ longitudinal section and the transverse focal-plane section. The decrease in the on-axis response with increasing $z$ reflects the defocus-dependent spreading of the PINN-derived excitation field within the modeled object-space region; it should not be interpreted as absorption or as propagation loss between the specimen and detector.

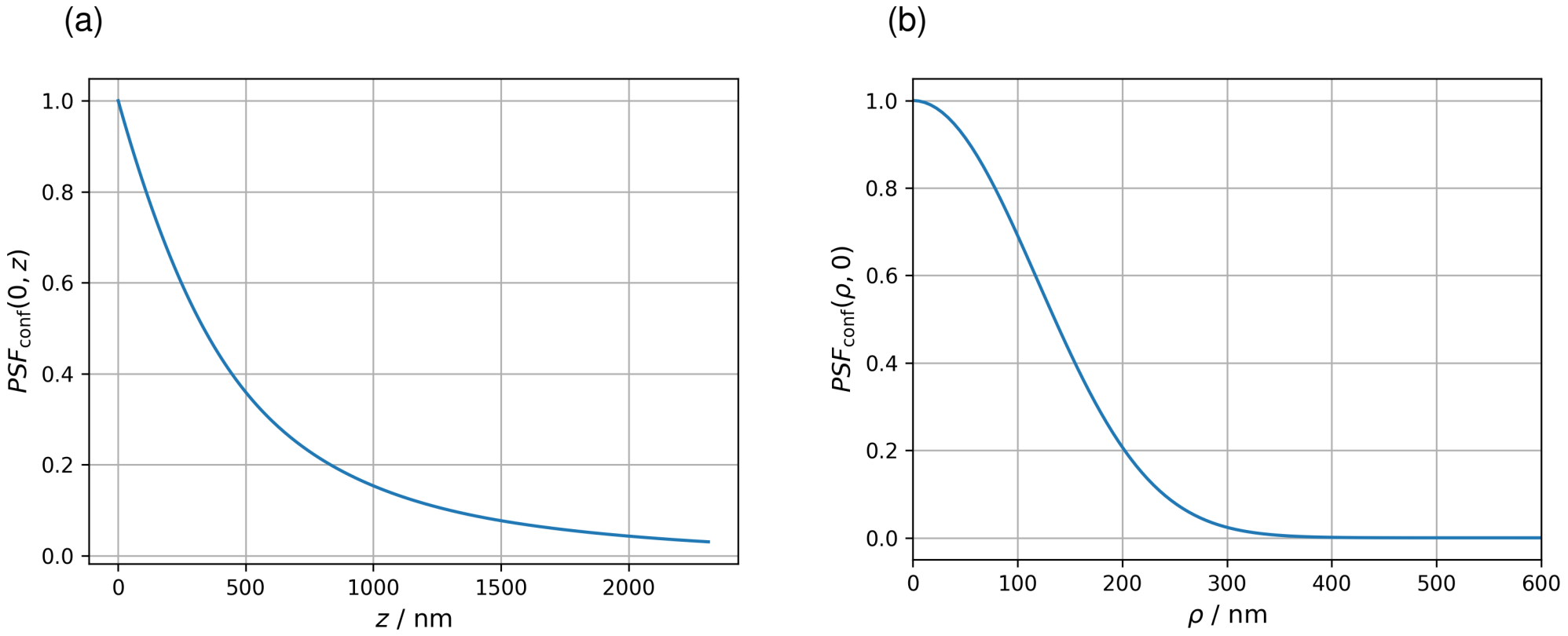

Fig. S2. Peak-normalized one-dimensional profiles of the effective confocal PSF for the red GATTA-bead configuration. (a) Positive-$z$ on-axis response, showing the reduction in confocal sensitivity with increasing defocus. (b) One-sided focal-plane radial response.

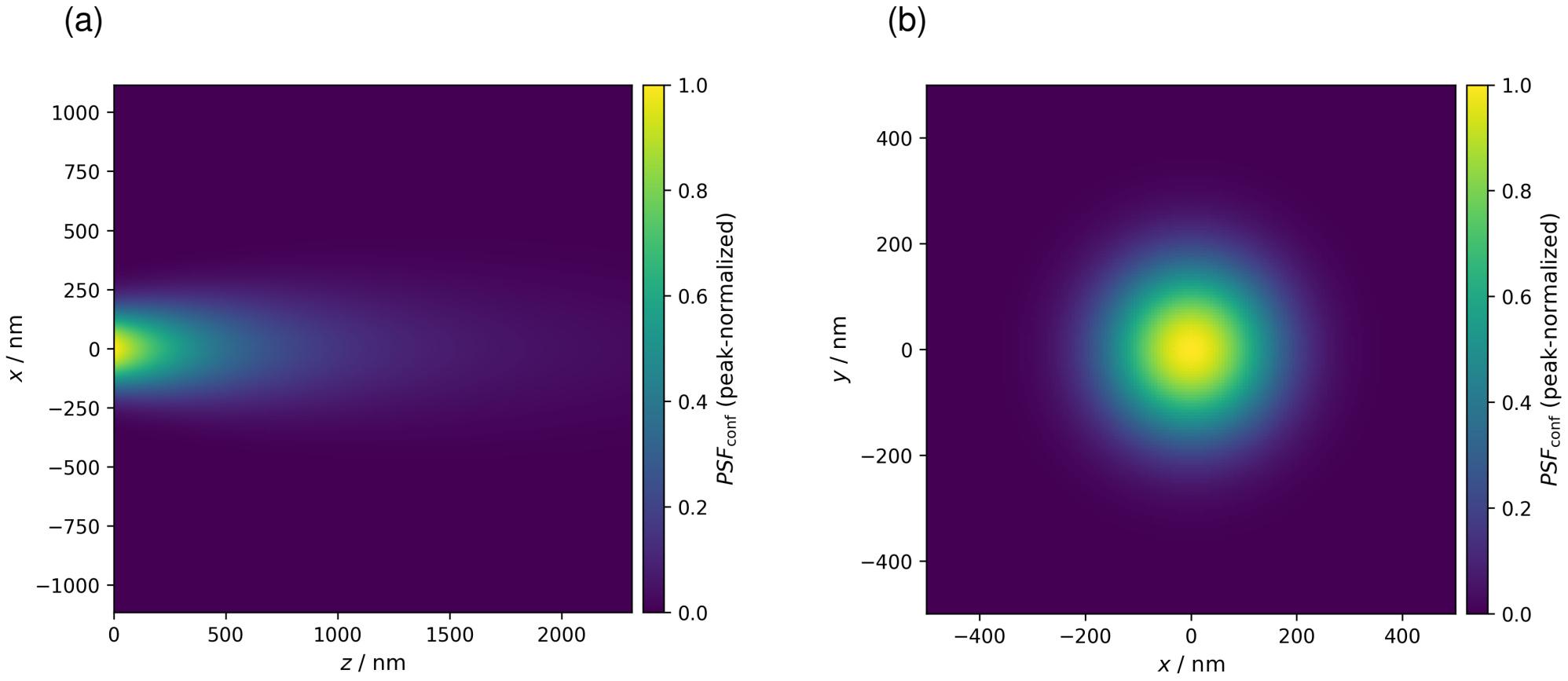

Fig. S3. Peak-normalized sections of the effective confocal PSF for the red GATTA-bead configuration. (a) Positive-$z$ longitudinal section at $y = 0$, showing the defocus-dependent response obtained from the PINN-derived field evolution. (b) Transverse focal-plane section constructed from the PINN-evaluated field at $z = 0$ using the adopted illumination–detection model.

## 5. Analytical Gaussian-beam reference

The prescribed waist-plane field used in the paper is

$$A(\rho, 0) = E_0 \exp\left(-\frac{\rho^2}{\omega_0^2}\right). \tag{S35}$$

It provides two complementary analytical references. First, its focal-plane intensity gives a closed form lateral confocal profile and FWHM under the matched illumination–detection and small pinhole approximations. Second, the corresponding paraxial Gaussian-beam solution provides a propagation reference away from the waist plane.

### *5.1. Focal-plane confocal profile and lateral FWHM*

From Eq. (S35), the peak-normalized analytical illumination PSF is

$$\frac{PSF_{\mathrm{i}}^{\mathrm{an}}(\rho, 0)}{PSF_{\mathrm{i}}^{\mathrm{an}}(0, 0)} = \frac{|A(\rho, 0)|^2}{|A(0, 0)|^2} = \exp\left(-\frac{2\rho^2}{\omega_0^2}\right). \tag{S36}$$

Under the matched illumination–detection and small pinhole approximations, the peak-normalized analytical confocal profile is therefore

$$\frac{PSF_{\mathrm{conf}}^{\mathrm{an}}(\rho, 0)}{PSF_{\mathrm{conf}}^{\mathrm{an}}(0, 0)} = \left[\frac{PSF_{\mathrm{i}}^{\mathrm{an}}(\rho, 0)}{PSF_{\mathrm{i}}^{\mathrm{an}}(0, 0)}\right]^2 = \exp\left(-\frac{4\rho^2}{\omega_0^2}\right). \tag{S37}$$

The positive radial half-maximum crossing satisfies

$$\exp\left[-\frac{4(\rho_{1/2}^{\mathrm{an}})^2}{\omega_0^2}\right] = \frac{1}{2}, \tag{S38}$$

which gives

$$\rho_{1/2}^{\mathrm{an}} = \frac{\omega_0}{2}\sqrt{\ln 2}. \tag{S39}$$

Using the two-sided lateral reconstruction described in Sec. 4, the analytical lateral FWHM is

$$\mathrm{FWHM}_{\mathrm{an}} = 2\rho_{1/2}^{\mathrm{an}} = 0.61 \frac{\lambda_{\mathrm{ex}}}{NA} \sqrt{\ln 2}. \tag{S40}$$

For the red GATTA-bead configuration, $\lambda_{\mathrm{ex}} = 640$ nm and $NA = 1.4$, yielding

$$\mathrm{FWHM}_{\mathrm{an}} = 232.2 \text{ nm}. \tag{S41}$$

This value is the analytical focal-plane width implied by the prescribed Gaussian input and the adopted confocal approximations, rather than an independent prediction of the realized microscope.

### 5.2. *Paraxial Gaussian-beam propagation reference*

For the propagation reference, the standard paraxial Gaussian-beam solution associated with Eq. (S35) is considered [1, Sec. 5]. Using the carrier-envelope decomposition as in the paper, the analytical complex envelope is

$$A^{\mathrm{an}}(\rho, z) = \frac{E_0}{1 + i\zeta} \exp\left[-\frac{\rho^2}{\omega_0^2(1 + i\zeta)}\right], \qquad \zeta = \frac{z}{z_R}, \tag{S42}$$

where $z_R = \pi\omega_0^2\kappa$. At the terminal plane $z = L$,

$$A^{\mathrm{an}}(\rho, L) = \frac{E_0}{1 + i\zeta_L} \exp\left[-\frac{\rho^2}{\omega_0^2(1 + i\zeta_L)}\right], \qquad \zeta_L = \frac{L}{z_R}. \tag{S43}$$

Eq. (S43) could be used as a validation reference or as a soft regularization term at $z = L$. It was not enforced during the PINN training reported in this work.

## 6. Experimental acquisition of the measured reference PSF

The confocal PSF measured from the microscope and used in the main manuscript was determined from fluorescence images of nominally 23 nm red GATTA-Beads (GATTAQuant, Munich, Germany), acquired in the study reported in [5]. Confocal imaging was performed using an Abberior Infinity Line microscope (Abberior Instruments, Göttingen, Germany). The setup was configured with an Olympus IX83 microscope body and a 60× UPLXAPO60XO oil-immersion objective ($NA = 1.4$, Evident). The microscope was controlled using Imspector software (version 16.3.19713-w2408).

Fluorescence was excited at 640 nm and detected over 650–763 nm. Images were acquired with a lateral sampling interval of 20 nm in both directions. The physical pinhole diameter was 100 $\mu$m, corresponding to approximately 1.01 Airy units. Bead images were acquired with a dwell time of 10 $\mu$s per pixel, with detection gating disabled.

The measured PSF was determined from fluorescence images acquired on the actual confocal microscope, whereas the Huygens-simulated reference PSF was generated computationally in the same study. The PINN-derived PSF was constructed independently using the reduced optical model described in the main manuscript.

## 7. Experimental macrophage specimens and fluorescence imaging

The experimental-image deconvolution analysis used 46 previously acquired confocal fluorescence images of mitochondria in human primary M2 monocyte-derived macrophages, as described in the main manuscript [5,6]. The methodology for the isolation, differentiation, and polarization of human monocyte-derived macrophages, including their phenotypic characterization, is described by Günther et al. [7]. Mitochondria were immunolabeled for translocase of the outer mitochondrial membrane 20 (TOM20) and visualized using Abberior STAR RED. No additional macrophage preparation or image acquisition was performed for the present study.

## 8. Composite score ranking and complementary deconvolution examples

### *8.1. Composite score definition*

The experimental macrophage images described in Sec. 7 were used to compare Richardson–Lucy reconstructions obtained with the measured, Huygens-simulated, and PINN-derived confocal PSFs. The composite score was introduced solely to rank experimental images for illustrative visualization in the main article and this supplement. It combines RMSE, MAE, SSIM, and Pearson correlation on a common higher-is-better scale. The score is not treated as an independent image-quality metric and is not used as primary evidence for the quantitative comparison between the computational PSFs.

For each experimental image $k = 1, \ldots, 46$, the two computational PSF sources are indexed by $j \in \{\mathrm{sim}, \mathrm{PINN}\}$. Let $M_j^{(k)}$ denote the RMSE or MAE between the corresponding normalized reconstruction $\widetilde{O}_j^{(k)}$ and the measured-PSF reconstruction $\widetilde{O}_{\mathrm{mes}}^{(k)}$. The error values are converted to higher-is-better scores using global min–max scaling,

$$s_{M,j}^{(k)} = 1 - \frac{M_j^{(k)} - M_{\min}}{M_{\max} - M_{\min}}, \qquad M \in \{\mathrm{RMSE}, \mathrm{MAE}\}, \tag{S44}$$

where $M_{\min}$ and $M_{\max}$ are computed separately for RMSE and MAE from the combined PINN-derived and Huygens-simulated results over all 46 images. SSIM is retained on its native $[0, 1]$ scale, whereas Pearson correlation is mapped from $[-1, 1]$ to $[0, 1]$,

$$s_{\mathrm{SSIM},j}^{(k)} = \mathrm{SSIM}_j^{(k)}, \qquad s_{r,j}^{(k)} = \frac{r_j^{(k)} + 1}{2}. \tag{S45}$$

The four normalized quantities are then combined with equal weight,

$$C_j^{(k)} = \frac{1}{4} \left[ s_{\mathrm{RMSE},j}^{(k)} + s_{\mathrm{MAE},j}^{(k)} + s_{\mathrm{SSIM},j}^{(k)} + s_{r,j}^{(k)} \right], \tag{S46}$$

where larger values indicate closer aggregate agreement with the measured-PSF reconstruction under the adopted four-metric ranking. For each image,

$$G_C^{(k)} = C_{\mathrm{PINN}}^{(k)} - C_{\mathrm{sim}}^{(k)}. \tag{S47}$$

A positive $G_C^{(k)}$ indicates a larger composite score for the PINN-derived reconstruction. The three images with the largest positive values of $G_C^{(k)}$ are shown in the main article as illustrative high-separation examples. They therefore represent the upper end of the observed separation between the PINN-derived and Huygens-simulated reconstructions according to the adopted ranking and are not intended to constitute a representative subset of the dataset. The ranking is used only for visualization; the quantitative conclusions are based on the individual RMSE, MAE, SSIM, and Pearson correlation results over all 46 images.

### *8.2. Examples with the smallest positive composite score differences*

To complement the high-separation examples in the main article, Fig. S4 presents the three images with the smallest positive values of $G_C^{(k)}$ among the 46 evaluated images. These cases represent the lower end of the observed separation between the PINN-derived and Huygens-simulated reconstructions according to the adopted ranking.

Consistent with their smaller composite score differences, the visual differences between the PINN-derived and Huygens-simulated reconstructions are less pronounced for these images than for the high-separation examples. Nevertheless, RMSE, MAE, SSIM, and Pearson correlation each indicate closer agreement of the PINN-derived reconstruction with the measured-PSF reconstruction for all three selected cases. These examples are complementary visualizations; the primary quantitative comparison is based on all 46 experimental images.

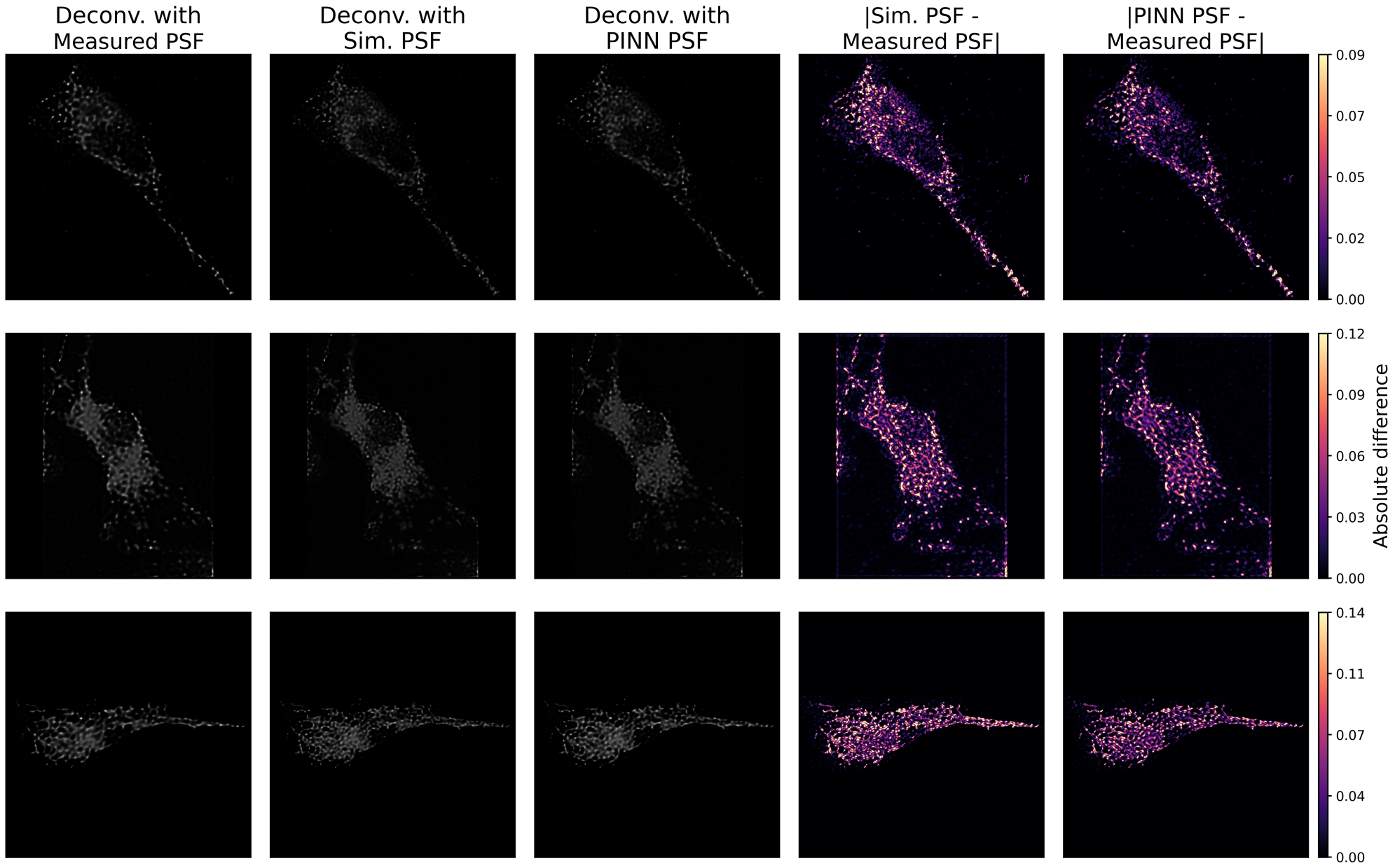

Fig. S4. Experimental confocal images corresponding to the three smallest positive composite score differences between the PINN-derived and Huygens-simulated reconstructions. The first three columns show reconstructions obtained using the measured, Huygens-simulated, and PINN-derived focal-plane PSFs, respectively. The fourth and fifth columns show the corresponding absolute differences from the measured-PSF reconstruction. Within each row, the reconstruction panels share a common intensity scale, and the two difference maps share a common color scale.